%% file: SelfDual_YM_Main.tex
\newif\ifaps
\IfFileExists{revtex4-2.cls}{%
  \apstrue
  \documentclass[
    aps,
    prl,
    reprint,
    amsmath,
    amssymb,
    superscriptaddress,
    longbibliography,
    preprintnumbers
]{revtex4-2}
}{%
  \apsfalse
  \documentclass[10pt,twocolumn,letterpaper]{article}
}
\usepackage[T1]{fontenc}
\usepackage{lmodern}
\usepackage{amsmath,amssymb,mathtools,bm}
\usepackage{microtype}
\usepackage{graphicx,booktabs}
\usepackage{xcolor}
\usepackage[normalem]{ulem}

\definecolor{YAgreen}{rgb}{0,0.45,0.15}
\providecommand{\zb}{}\renewcommand{\zb}{\times}

\ifaps\else
  \usepackage[letterpaper,left=0.7in,right=0.7in,top=0.66in,bottom=0.72in,columnsep=0.28in]{geometry}
  \usepackage{titlesec,cite}
  \titleformat{\section}{\normalfont\bfseries\normalsize}{\thesection.}{0.55em}{}
  \titleformat{\subsection}{\normalfont\itshape\normalsize}{\thesubsection.}{0.45em}{}
  \titlespacing*{\section}{0pt}{8pt plus 1pt minus 1pt}{4pt}
  \titlespacing*{\subsection}{0pt}{7pt plus 1pt minus 1pt}{3pt}
\fi
\usepackage[hidelinks]{hyperref}

\usepackage{tikz}
\usetikzlibrary{arrows.meta,calc,decorations.markings,decorations.pathreplacing}
\definecolor{prlink}{HTML}{203B55}
\definecolor{prlacc}{HTML}{2E6B73}
\definecolor{prlwarm}{HTML}{9A4A1E}
\tikzset{
 negl/.style={draw=red!60!black,thick},
 sdl/.style={draw=red!60!black,thick,densely dashed},
 posl/.style={draw=black!45,thick},
 rstub/.style={draw=prlacc,line width=2.6pt},
 vtx/.style={circle,draw=prlink,line width=0.5pt,fill=white,inner sep=0.4pt,minimum size=9pt,
   font=\tiny,text=prlink,execute at begin node={$\mathcal V_{#1}$}},
 vtx/.default={},
 edg/.style={draw=prlink,thick,postaction={decorate},
   decoration={markings,mark=at position 0.62 with {\arrow{Stealth}}}},
 blk/.style={draw=prlacc,fill=prlacc!15},
 lab/.style={font=\scriptsize},
 cutl/.style={draw=prlwarm,very thick,densely dotted},
 zbc/.style={circle,draw=red!60!black,thick,fill=white,inner sep=1.1pt},
 band/.style={fill=prlacc!16,draw=none},
 bandb/.style={fill=prlacc!7,draw=none},
 prlneg/.style={negl},prlflp/.style={sdl},prlpos/.style={posl},
 prlfootneg/.style={zbc},
 prlfootflp/.style={inner sep=0pt},prlfootpos/.style={inner sep=0pt}}
\tikzset{
 negla/.style={negl,postaction={decorate},decoration={markings,mark=at position 0.45 with {\arrowreversed{Stealth[length=3.2pt]}}}},
 posla/.style={posl,postaction={decorate},decoration={markings,mark=at position 0.6 with {\arrow{Stealth[length=3.2pt]}}}},
 mrg/.style={posl,line width=1.4pt,postaction={decorate},decoration={markings,mark=at position 0.6 with {\arrow{Stealth[length=3.6pt]}}}},
 nvtx/.style={circle,draw=prlink,line width=0.5pt,fill=white,inner sep=0pt,minimum size=8pt,font=\scriptsize,text=prlink,
   execute at begin node={$-$}},
 pvtx/.style={circle,draw=black!55,line width=0.5pt,fill=white,inner sep=0pt,minimum size=7pt,font=\tiny,text=black!70,
   execute at begin node={$+$}}}

\newcommand{\prlStub}[2]{\draw[rstub] (#1,0.09)--($(#1,0.09)!0.3!(#2)$);}

\hypersetup{pdftitle={A Self-Dual Expansion for de Sitter Gluon Wavefunctions},
 pdfsubject={PRL working draft with supplemental derivations}}
\newcommand{\dd}{\mathrm d}
\newcommand{\tr}{\operatorname{tr}}
\newcommand{\FP}{\operatorname{FP}}

\allowdisplaybreaks[1]
\newcommand{\manuscripttitle}{A Self-Dual Expansion for De Sitter Yang--Mills Wavefunctions}
\newcommand{\abstracttext}{%
We derive a recursive representation of tree-level Yang--Mills wavefunction coefficients in four-dimensional de Sitter space at arbitrary multiplicity and helicity. The result is organized in terms of a double expansion: the first can be viewed as expanding around generalized self-dual solutions, whilst the second is an organization of the latter in terms of an expansion in maximally helicity-violating vertices, a curved-space counterpart of the Cachazo--Svr\v{c}ek--Witten (CSW) representation. }

\begin{document}

  \ifaps
  \preprint{MPP-2026-230}
  \title{\manuscripttitle}
  \author{Yu-tin Huang}
  \affiliation{Department of Physics and Center for Theoretical Physics,
  National Taiwan University, Taipei 10617, Taiwan}
  \affiliation{Physics Division, National Center for Theoretical Sciences,
  Taipei 10617, Taiwan}
  \affiliation{Max Planck--IAS--NTU Center for Particle Physics, Cosmology and
  Geometry, Taipei 10617, Taiwan}
  \author{Chia-Kai Kuo}
  \affiliation{Max-Planck-Institut f\"ur Physik,
  Werner-Heisenberg-Institut, D-85748 Garching bei M\"unchen, Germany}
  \author{Yohan Liu}
  \affiliation{Department of Physics and Center for Theoretical Physics,
  National Taiwan University, Taipei 10617, Taiwan}
  \author{Jiajie Mei}
  \affiliation{Institute of Physics, University of Amsterdam,
  Amsterdam, 1098 XH, The Netherlands}
  \begin{abstract}\abstracttext\end{abstract}
  \maketitle
\else
  \twocolumn[{
    \begin{center}
      {\Large\bfseries\manuscripttitle\par}
      \vspace{5pt}
      {\small Yu-tin Huang\textsuperscript{1,2,3},
      Chia-Kai Kuo\textsuperscript{4},
      Yohan Liu\textsuperscript{1}, and
      Jiajie Mei\textsuperscript{5}\par}
      \vspace{4pt}
      \begin{minipage}{0.98\textwidth}
        \centering\footnotesize\itshape
        \textsuperscript{1}Department of Physics and Center for Theoretical Physics,
        National Taiwan University, Taipei 10617, Taiwan\par
        \textsuperscript{2}Physics Division, National Center for Theoretical Sciences,
        Taipei 10617, Taiwan\par
        \textsuperscript{3}Max Planck--IAS--NTU Center for Particle Physics, Cosmology and
        Geometry, Taipei 10617, Taiwan\par
        \textsuperscript{4}Max-Planck-Institut f\"ur Physik,
        Werner-Heisenberg-Institut, D-85748 Garching bei M\"unchen, Germany\par
        \textsuperscript{5}Institute of Physics, University of Amsterdam,
        Amsterdam, 1098 XH, The Netherlands\par
      \end{minipage}
      \par\vspace{5pt}
      {\small Working draft --- 26 November 2026\par}
      \vspace{9pt}
      \begin{minipage}{0.93\textwidth}
        \small\abstracttext
      \end{minipage}
    \end{center}
    \vspace{8pt}
  }]
\fi
\raggedbottom

\section*{Introduction}

The existence of an integrable sector within the classical dynamics often gives rise to hidden simplicity that is obscured in conventional perturbative expansions. Tree-level gluon scattering in
four-dimensional Yang--Mills theory provides a striking example. For
four or more gluons, the all-plus and single-minus amplitudes vanish,
while the first nontrivial helicity sector has the compact maximally
helicity-violating (MHV) form. The Cachazo--Svr\v{c}ek--Witten (CSW)
expansion builds general tree amplitudes from MHV vertices \cite{CSW}.
Its Lagrangian origin makes the role of self-dual Yang--Mills explicit:
a nonlinear field redefinition turns the self-dual part of the action
into a quadratic theory, with the remaining interactions becoming MHV
vertices \cite{ChalmersSiegel,Mansfield,EttleMorris,FengHuang}.

Classical Yang--Mills theory is conformally invariant in four dimensions.
Its de Sitter wavefunction can therefore be studied on a Euclidean flat half-space
after continuation of the Bunch--Davies contour. This suggests that an
organization around the self-dual sector should also simplify tree-level
wavefunction coefficients.
Recent studies of self-dual actions, holographic boundary conditions,
and symmetry-based correlators develop this perspective
\cite{ChowdhuryAdS,Skvortsov,ChowdhuryNagy}. In full Yang--Mills theory, explicit gluon wavefunction coefficients are known through six points in terms of momenta and polarizations~\cite{HeCuts}. At four-point, the helicity components were found to take surprisingly simple compact forms \cite{BeyondDisc}, and
Nabavi et al. constructed an all-multiplicity representation in terms of
disc diagrams and contact terms, determining the contacts in the
all-plus, single-minus, and MHV sectors \cite{Nabavi}. He, Mei, and Mo derived an all-plus sewing representation directly from a self-dual reference solution
\cite{HeAllPlus}. All-multiplicity amplitude expansions of AdS$_4$ gluon correlators have been
developed using Berends--Giele recursion~\cite{GomezAmp}, with analogous constructions for
self-dual Yang--Mills theory and gravity~\cite{GomezSD}. These results motivate a systematic derivation of the
helicity hierarchy from the classical dynamics. Rather than generating the building blocks by Berends--Giele
recursion, we exploit self-dual integrability to obtain explicit helicity-dependent building blocks:
Parke--Taylor-type vertices and merging-edge factors.

In this Letter we determine the chiral contacts $V_n$ at arbitrary
multiplicity and helicity. Expanding around a chiral reference solution
gives the color-ordered tree-level wavefunction coefficient in the form
\begin{equation}
 \psi_n=V_n+g_n[V].
 \label{eq:split}
\end{equation}
Here $g_n[V]$ is fixed by planar sewings of lower-point contacts, so the
only new ingredient at each multiplicity is the chiral contact $V_n$.
To simplify the computation of $V_n$, we use a field redefinition that linearizes self-dual
evolution and track how it transforms the boundary source. 

In concurrent work, Adamo et al.~\cite{AdamoConcurrent} construct nonlinear boundary conditions for which the MHV
correlator takes the Parke--Taylor form divided by the total energy, and recover ordinary Dirichlet correlators by a
boundary reconstruction. The two constructions share a Wilson-line field redefinition that linearizes self-dual
evolution. Here we keep the Dirichlet source fixed and use an auxiliary chiral Green function to determine the contacts
entering the discontinuity expansion of the physical wavefunction.

\section{Expansion around the self-dual reference solution}
\label{sec:kernel}

In radial gauge $A_z=0$, the Yang--Mills action in first order formalism is given as, 
\begin{equation}
 S[A,\Pi_A]=\int_0^\infty\!\dd z\,\dd^3x\,
       \tr\bigl(\Pi_A\cdot H-2\Pi_A^2\bigr)+\mathcal{B}\,,
 \label{eq:first-order-action}
\end{equation}
where $\mathcal{B}$ are boundary terms,  $B[A]=\nabla\times A+gA\times A$ and $H=\partial_z A-B[A]$. Integrating out $\Pi_A$ recovers the usual Yang--Mills action. Omitting the term quadratic in $\Pi_A$ makes $\Pi_A$ a Lagrange
multiplier imposing the self-dual condition $H=0$. This is the self-dual truncation of Chalmers--Siegel in half-space \cite{ChalmersSiegel}. Thus the
$\Pi_A^2$ term can be viewed as perturbations around the self-dual sector.

We work with color-ordered wavefunction coefficients with the overall
momentum delta function removed. An external leg has $E_i=|p_i|$ and
polarizations satisfying $ip_i\times \epsilon_i^\pm=\mp E_i \epsilon_i^\pm$, with $
 \epsilon_i^\pm\cdot \epsilon_i^\pm=0$ and $\epsilon_i^+\cdot \epsilon_i^-=-2$. The spinors $\lambda_i,\bar\lambda_i$ of leg $i$ are defined through
$p_i=\tfrac12\,\lambda_i\boldsymbol\sigma\bar\lambda_i$. A leg label carries its helicity as a superscript,
$i^{h_i}$ with $h_i=\pm$, and we expand the bulk field over all nonempty ordered words
$W=(i_1^{h_1}\cdots i_m^{h_m})$:
\[
 A(x,z)=\sum_{W\ne\varnothing}
 T_W A_W(z)e^{iP_W\cdot x},
\]
with $T_W=T_{i_1}\cdots T_{i_m}$ the color matrices,
$P_W=p_{i_1}+\cdots+p_{i_m}$, $E_W=|P_W|$, and $A_W(z)$ the color-stripped current. The source is the
boundary value
\[
 A(x,0)=a(x)=\sum_{i,h_i}T_{i}\,\epsilon_i^{h_i}e^{ip_i\cdot x}=a^++a^-,
\]
with $a^+$ containing only positive helicity legs. We will use $k$ to denote the number of negative helicity legs, i.e. for all plus $k=0$.

\subsection{The auxiliary self-dual solution}
Self-duality only allows for positive-helicity source, thus we aim to construct $A_{\rm ch}$ such that
$\partial_z A_{\rm ch}=B[A_{\rm ch}]$ for $A_{\rm ch}[a^+]$. For each ordered word $W$, the self-dual equation reads
\begin{equation}
  (\partial_z {-}i P_W \times) A_{\rm ch, W}
  = g \sum_{W=UV} A_{\rm ch, U} \times A_{\rm ch, V},
  \label{eq:SDword}
\end{equation}
where the sum runs over all ways of splitting $W$ into two nonempty
consecutive words $U$ and $V$. 
Differentiating Eq.~\eqref{eq:SDword} once and using self-duality of the
shorter currents gives the second-order Yang--Mills equation.
We can therefore generate the same solution using a Green function of
the free Yang--Mills operator
$\mathcal O_P=-\partial_z^2+(iP\times)^2$. In addition to vanishing at
$z=0$, its response above the source must obey the first-order
self-dual equation. We therefore define $G_{\rm ch}$ by
\[
 \begin{gathered}
 \mathcal O_{P,z}G_{\rm ch}(P;z,w)=\delta(z-w),\\
 G_{\rm ch}(P;0,w)=0,\quad (\partial_z{-}iP{\times})G_{\rm ch}(P;z,w)=0
 \quad(z>w).
 \end{gathered}
\]
At momentum $P$, the curl eigenvalues are
$(-E,+E,0)$, with $E=|P|$. Thus the positive-helicity channel decays,
the negative-helicity channel grows, and the longitudinal channel is
constant for $z>w$. These conditions uniquely fix $G_{\rm ch}$ to, 
\begin{align}
 G_{{\rm ch},ab}
 &=-\frac{\epsilon_a^+\epsilon_b^-}{4E}
   [e^{-E|z-w|}-e^{-E(z+w)}]\notag\\
 &\quad+\frac{\epsilon_a^-\epsilon_b^+}{4E}
   [e^{E|z-w|}-e^{E(z+w)}]
   +\frac{P_aP_b}{E^2}\min(z,w)\,.
\end{align}
The auxiliary solution is then defined through the Yang--Mills Schwinger--Dyson equations
\begin{equation}
 \begin{aligned}
 A_{{\rm ch},W}(z)&=K_W(z)\\
 &\quad-4\FP\!\int_0^\infty\!\dd w\,G_{\rm ch}(P_W;z,w) \cdot\,\bigl(S'[A_{\rm ch}]\bigr)_W(w),
 \end{aligned}
 \label{eq:classical-recursions}
\end{equation}
where $S'=\delta S_{\rm int}/\delta A$, $\FP$ is the finite-part prescription of \ref{sm:rk:section} for radial integrals involving the growing chiral solution. $K$ is the free solution and is non-zero only for one-letter words $K_{(i)}(z)=\epsilon_i^{h_i}e^{-E_iz}$. Note that  
$A_{\rm ch}$ is not self-dual for general helicity. It does however solve the Yang--Mills equation.

\subsection{Chiral contacts and their sewings}
\label{sec:kernel:sewing}

Let $V_n$, the $n$-point chiral contact, denote the sum of connected planar trees with the original
Yang--Mills vertices and internal lines $G_{\rm ch}$. All other terms
in the expanded physical tree sum contain at least one difference
propagator, which factorizes~\cite{HeAllPlus}:
\begin{eqnarray}
 (G_{\rm phys}-G_{\rm ch})_{ab}
 &=&\frac{\epsilon_a^-(P)\epsilon_b^+(P)}{4E}\,d_E(z)d_E(w),\nonumber\\
 d_E(z)&=&e^{-Ez}-e^{Ez}.
 \label{eq:Gdifference}
\end{eqnarray}
Note that the two factors of $d_E$ essentially cut the two sides of the propagator. The divergence from the growing mode will cancel against that from the chiral propagator in \eqref{eq:classical-recursions}. For later convenience, we will denote a cut leg $i$ as  $i_\times$.

Following Ref.~\cite{Nabavi}, we denote the resulting disc vertex by
\begin{equation}
 W_v=
 \operatorname{Disc}_{E_{i_1}^2,\ldots,E_{i_q}^2}
 V_{p+q},
 \label{eq:discvertex}
\end{equation}
where vertex $v$ has $p$ original external legs and $q$ cut legs
$i^-_{1,\zb},\ldots,i^-_{q,\zb}$, with all legs in their induced cyclic order. A cut leg $i_a$ carries the total
momentum of the legs on its side, of magnitude $E_{i_a}$.
Each discontinuity acts on its cut leg $i$ by replacing the physical wave
$\epsilon_i^-e^{-E_iz}$ with $\epsilon_i^-d_{E_i}(z)$.

Expanding every internal propagator as
$G_{\rm phys}=G_{\rm ch}{+}(G_{\rm phys}{-}G_{\rm ch})$, we cut the difference
lines and sum all chiral trees within each resulting cell into its
chiral contact $V$. This gives Eq.~\eqref{eq:split}, with
\begin{equation}
 g_n[V]=
 \sum_G
 \left(\prod_{I\in\mathrm{Int}(G)}\frac1{E_I}\right)
 \prod_{v\in\mathrm{Vert}(G)}W_v.
 \label{eq:sewing}
\end{equation}
For all-plus legs this is the color ordered preserving sewing expansion of Ref.~\cite{HeAllPlus}, and Ref.~\cite{Nabavi} extended it to
general helicities.
 Here $\mathrm{Int}(G)$ and $\mathrm{Vert}(G)$
denote its internal lines and vertices.

\section{Root representations and field redefinition}
\label{sec:map}

\subsection{Root representation of $V_n$}

We now focus on the chiral contacts $V_n$. We use $V_n[S]$ to indicate the set of negative-helicity legs $S$. In Eq.~\eqref{eq:classical-recursions} the second term of $A_{{\rm ch},W}$ holds $A_{\rm ch}$ on words inside $W$,
each again given by Eq.~\eqref{eq:classical-recursions}, and so on down to one-letter words, where only $K$
remains. Substituting this solution into $S'[A_{\rm ch}]$ therefore
generates connected planar trees with one open root.
Choose any external root $r$, with polarization $\epsilon_r=\epsilon_r^{h_r}$,
and let $W_r$ be the complementary word in cyclic order,
with $P_{W_r}=-p_r$, so that $V_n=V_{(rW_r)}$, with the word of length $n$ written out as the subscript. Contracting the open root with its physical
wave $\epsilon_r e^{-E_rz}$ and integrating its radial position counts
each tree once. Using the bulk field equation and
$A_{W_r}(0)=0$, we obtain, with $\FP$ the finite part of Eq.~\eqref{sm:rk:fp},
\begin{align}
 &V_{(rW_r)}=-\FP\int_0^\infty\!\dd z\,e^{-E_rz}\,
 \epsilon_r\cdot\bigl(S'[A_{\rm ch}]\bigr)_{W_r}
 \notag\\
 &\quad=\underbrace{-\frac14
 \left[e^{-E_rz}\epsilon_r\cdot
 \bigl(A'_{W_r}{+}E_rA_{W_r}\bigr)\right]_\infty}
 _{V^\infty_{(rW_r)}}
{+}\underbrace{\frac14\epsilon_r\cdot A'_{W_r}(0)}
 _{V^0_{(rW_r)}}\,.
 \label{eq:root}
\end{align}
We refer to Eq.~\eqref{eq:root} as the root representation. In 
$V^\infty_{(rW_r)}$, the notation $[\cdots]_\infty$ extracts the 
$z$-independent part of the expression inside the square brackets. 
At generic momenta, this singles out the $e^{E_r z}$ component of 
$A_{W_r}$. Denoting its coefficient by $R_+$, we obtain
$V^\infty_{(rW_r)}=-\frac{E_r}{2}\epsilon_r\cdot R_+$. 
Crucially, since $K_W=0$ for composite words, the component 
$R_+e^{E_W z}$ in $A_W$ originates entirely from 
$-4G_{\rm ch}S'[A_{\rm ch}]$, with its polarization fixed by the 
chiral kernel $G_{\rm ch}$. Consequently, $R_+$ is aligned with 
$\epsilon^-_{P_W}=\epsilon^-_{-p_r}=\epsilon_r^+$, and its 
contraction with a positive-helicity root vanishes.

For $k=0$ self-duality implies
$A'_{W_r}(0)=B[A]_{W_r}(0)$. Since $B[A]_{W_r}(0)$ is at most quadratic in $a$, we have 
\begin{equation}
 V_n[\varnothing]=0\quad(n\geq4),
 \qquad V_3[\varnothing]=\psi_3=\frac g4\,\epsilon_1^+\cdot(\epsilon_2^+\times \epsilon_3^+).
 \label{eq:allplus}
\end{equation}

\subsection{Field-redefinition}
A nonzero $V^\infty_{(rW_r)}$ requires a negative-helicity root. From now on we choose the root-source to be negative helicity.
Under a polynomial field redefinition
$b[A]=\sum_{m=0}^{M}c_m A^m$, local in $z$ with
$z$-independent coefficients, the coefficient of $e^{E_rz}$
in $b_{W_r}[A]$ receives a contribution only from the linear
term at generic momenta, and is therefore $c_1R_+$.
Indeed, every nonlinear contribution is a product of
proper-subword currents, whose exponential factors cannot
combine to produce $e^{E_rz}$ at generic momenta.
Said in another way, $V^\infty_{(rW_r)}$ defined in Eq.~(\ref{eq:root}) is invariant under local field redefinitions.

We choose to introduce a field redefinition that linearizes the self-dual evolution. For the two helicities and
$E_W=|P_W|$, it is
\begin{equation}
 b_W^\pm[A]=\mp\frac{1}{2}\sum_{W=B_1\cdots B_m}
 (\epsilon_{P_W}^{\mp}\cdot A_{B_1})
 \prod_{a=2}^m\frac{ig\,\epsilon_{P_W}^{\mp}\cdot A_{B_a}}
 {\epsilon_{P_W}^{\mp}\cdot P_{B_a\cdots B_m}}.
 \label{eq:map}
\end{equation}
The map is polynomial at fixed word length and nonlocal in the spatial directions. Its construction exploits the flatness of the self-dual connection on complex null two-planes: normalized residues of a common parallel-transport frame yield Eq.~\eqref{eq:map} in radial gauge, as detailed in \ref{app:linearizing-map}. This construction is closely related to the Wilson-line functional underlying Mansfield's canonical transformation, the field redefinition used in the Lagrangian formulation of the CSW rules~\cite{Kotko,Kakkad}.

Indeed, under the redefinition, the self-dual condition becomes 
\[
 \begin{gathered}
 (\partial_z\pm E_W)\,b_W^\pm[A]=0\,. \end{gathered}
\]
Define the Jacobian by
$\delta b_W^\pm=\sum_U\mathcal J^\pm_{W,U}[A]\cdot\delta A_U$, the first order bulk action in momentum space now becomes, 
\begin{equation}
 \begin{aligned}
 S_{\rm bulk}
 &={}\int\!\dd z\,\tr\!\biggl[
 \sum_{W,\pm}\Pi_{b,\bar W}^\pm(\partial_z\pm E_W)\,b_W^\pm
 +f(\Pi_b,b)\biggr],\\
 f(\Pi_b,b)&=-2\sum_{W,W'}\sum_{\pm,\pm'}\Pi^\pm_{b,W}M^{\pm,\pm'}_{W,W'}[b]\Pi^{\pm'}_{b,W'}\,,
 \end{aligned}
 \label{eq:transformed-action}
\end{equation}
where $\Pi_A=\bar{\mathcal J}\Pi_b$ and $M[b]=\mathcal J\bar{\mathcal J}$. We use the notation that barred quantities have their momentum flipped, for example $P_{\bar W}=-P_W$ and $\bar{\mathcal{J}}(P_W)=\mathcal{J}^T(-P_W)$.

The equation of motion now takes the form, 
\begin{equation}
 \begin{aligned}
 (\partial_z\pm E_W)\,b^\pm_W
 &=4\sum_{W'}\sum_{\pm'}M^{\pm,\pm'}_{\bar W,W'}[b]\,\Pi^{\pm'}_{b,W'},\\
 (\partial_z\mp E_W)\,\Pi^\pm_{b,\bar W}
 &=-2\sum_{W',W''}\sum_{\pm',\pm''}\\
 &\qquad\times\Pi^{\pm'}_{b,W'}\,
       \frac{\partial M^{\pm',\pm''}_{W',W''}[b]}{\partial b^\pm_W}\,\Pi^{\pm''}_{b,W''}.
 \end{aligned}
 \label{eq:canonical-equations}
\end{equation}
These linear differential operators have nonlinear sources, determined
recursively in the number of negative labels. The chiral boundary
prescription gives
\begin{equation}
 \begin{aligned}
 b^\pm_W(z&)={}e^{\mp E_Wz}b^\pm_W[a]{+}4\int_0^\infty\!\dd w\,\theta(z{-}w)\\
 &\qquad\times e^{\mp E_W(z-w)}\sum_{W'}\sum_{\pm'}M^{\pm,\pm'}_{\bar W,W'}[b(w)]\,\Pi^{\pm'}_{b,W'}(w),
 \end{aligned}
 \label{eq:bsolution}
\end{equation}
\begin{equation}
 \begin{aligned}
 \Pi^\pm_{b,\bar W}(z)={}&K^\pm_{\Pi_b,\bar W}(z)+2\FP\!\!\int_0^\infty\!\!\dd w\,\theta(w-z)\,e^{\pm E_W(z-w)}\\
 &\times\!\!\sum_{W',W''}\sum_{\pm',\pm''}\!\!\Pi^{\pm'}_{b,W'}\,\frac{\partial M^{\pm',\pm''}_{W',W''}[b]}{\partial b^\pm_W}\,\Pi^{\pm''}_{b,W''}\Big|_w,
 \end{aligned}
 \label{eq:pisolution}
\end{equation}
where, like $K$ in Eq.~\eqref{eq:classical-recursions}, the free term $K_{\Pi_b}$ is nonzero only on one-letter words,
$K^-_{\Pi_b,(i^-)}(z)=-E_ie^{-E_iz}$ on a negative leg, and it vanishes otherwise. The integral term vanishes
on one-letter words, since the two $\Pi_b$ of a vertex cannot share one letter.
Here $b_W[a]$ is Eq.~\eqref{eq:map} evaluated at $z=0$. Recall that $\Pi_A=\bar{\mathcal J}_b\Pi_b$, since the single word $\Pi_A$ corresponds to the free-solution so must $\Pi_b$. 

Using  Eq.~\eqref{eq:bsolution} we have, 
\begin{equation}
 \begin{aligned}
 &V^\infty_{(rW_{r})}=-E_r\bigl[e^{-E_rz}b^-_{W_{r}}(z)\bigr]_\infty\\
 &={-}E_r\Bigl( b^-_{W_{r}}[a]{+}4\FP\!\int_0^\infty\!\dd z\,e^{-E_rz}\\
 &\qquad\times\sum_{W'}\sum_{\pm'}M^{-,\pm'}_{\bar W_r,W'}[b(z)]\,\Pi^{\pm'}_{b,W'}(z)\Bigr).
 \end{aligned}
 \label{eq:central}
\end{equation}
For $k=1$, we choose the sole negative-helicity leg as the root. Since all remaining legs carry positive helicity, $\Pi_b$ vanishes and $V^0_{(rW_{r})}=0$ for $n\geq4$. Hence
\begin{equation}
 \boxed{V_n[r]=V^\infty_{(rW_{r})}=-E_r\,b^-_{W_{r}}[a^+],\quad n\geq4.}
 \label{eq:oneminus}
\end{equation}
Thus the single-minus chiral contact is simply the boundary value of our field redefinition! Equation~\eqref{eq:oneminus} agrees with
Ref.~\cite{BeyondDisc} at $n=4$ and Ref.~\cite{Nabavi} for all $n$. At three points we have $V^0_{(rW_{r})}=g\epsilon_r^-\cdot(\epsilon_j^+\times\epsilon_k^+)/4$.

\section{Beyond $k=1$}
\label{sec:mixed}
\tikzset{physl/.style={draw=red!60!black,thick},
 physdot/.style={circle,fill=red!60!black,inner sep=1.1pt}}%

For $k\geq2$, we can further simplify by decomposing the negative helicity leg as   
\begin{equation}
\epsilon_i^-e^{-E_iz}=\epsilon_i^-d_{E_i}(z)-F_i\bigl(\epsilon_i^+e^{-E_iz}\bigr)\,,
\label{eq: difdef}
\end{equation}
where the flip operation $F_i$ acts on the spinors of leg $i$ as
$(\lambda_i,\bar\lambda_i,E_i)\mapsto(\bar\lambda_i,\lambda_i,-E_i)$. This implies that we can treat the second contribution in Eq.~\eqref{eq: difdef} as a positive helicity leg, and thus effectively reducing $k$. Thus for $k\geq1$, $V_n[S]$ can be separated into a sum over $k, k{-}1, k{-}2, \cdots,1$ contributions, where for each contribution the negative helicity legs are cut. This leads to 
\begin{equation}
 {\setlength{\fboxsep}{3pt}\boxed{V_n[S]=\sum_{Y\subseteq S}(-1)^{|Y|}\Bigl(\prod_{i\in Y}F_i\Bigr)\,V_n\bigl[\{j^-_{\zb}\}_{j\in S\setminus Y}\bigr]\,}},
 \label{eq:flip-sum}
\end{equation}
This decomposition is schematically represented as
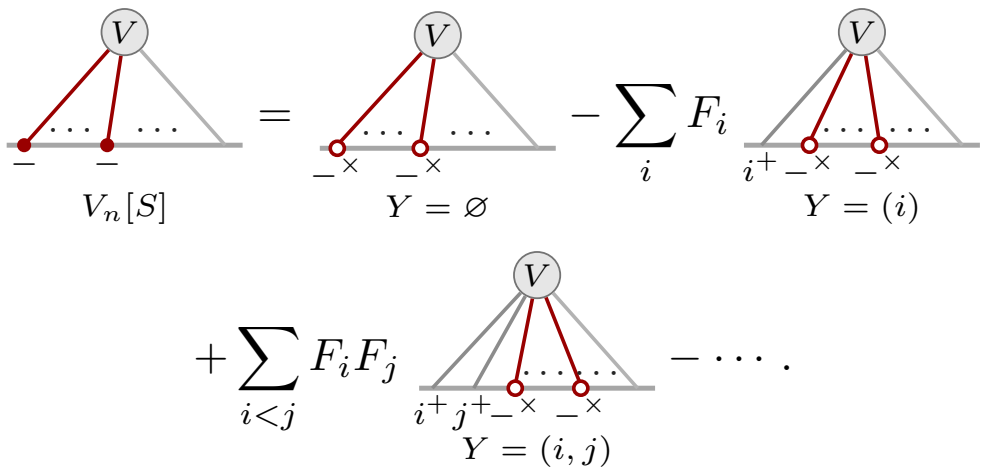
\begin{equation}
 \scalebox{0.85}{$\begin{gathered}
 \input{figs_prl/inline_subset_defs} \prlsblob{0.4/phys/{-},1.35/dots/,2.3/phys/{-},3.65/dots/,5.0/oth/}{$V_n[S]$}
 =\prlsblob{0.4/zb/{-}^{\zb},1.35/dots/,2.3/zb/{-}^{\zb},3.65/dots/,5.0/oth/}{$Y=\varnothing$}
 -\sum_iF_i\,\prlsblob{0.4/pos/i^+,1.5/zb/{-}^{\zb},2.3/dots/,3.1/zb/{-}^{\zb},4.05/dots/,5.0/oth/}{$Y=(i)$}\\[2pt]
 +\sum_{i<j}F_iF_j\,\prlsblob{0.3/pos/i^+,1.25/pos/j^+,2.2/zb/{-}^{\zb},2.95/dots/,3.7/zb/{-}^{\zb},4.35/dots/,5.0/oth/}{$Y=(i,j)$}
 -\cdots.
 \end{gathered}$}
 \label{eq:subset}
\end{equation}

We now focus on the cut chiral contacts $V_n[S_{\zb}]$, with every negative leg cut.

\subsection{The tree rule}\phantomsection\label{sec:general}%
For $k\geq2$, $V_n[S_{\zb}]$ is a sum over decorated planar tree graphs, with connected negative and positive internal vertices along with positive/negative external legs. Each graph contains $k{-}1$ ``negative'' vertices $\ominus$ with particular $z$-ordering along with $k$ negative helicity external legs. Each internal (black) edge $\mathcal I$ is assigned  a helicity $s_{\mathcal I}$, as well as a direction, pointing from lower to higher $\ominus$. The direction for negative helicity external legs flows downwards. A graph is admissible only if each $\ominus$ has exactly two outward arrows.

For positive helicity legs, flowing upward, we partition into consecutive subsets assigned to distinct $\ominus$. Within each subset we consider all possible groupings. If a grouping has more than one element it merges into a ``positive vertex'' $\oplus$ before connecting to the parent $\ominus$. The internal edge between $\oplus$ and $\ominus$ will be referred to as merging edge $\mathcal{M}$ (gray) with its helicity assignment denoted as $s_{\mathcal M}$. An example of such a graph is presented below: 
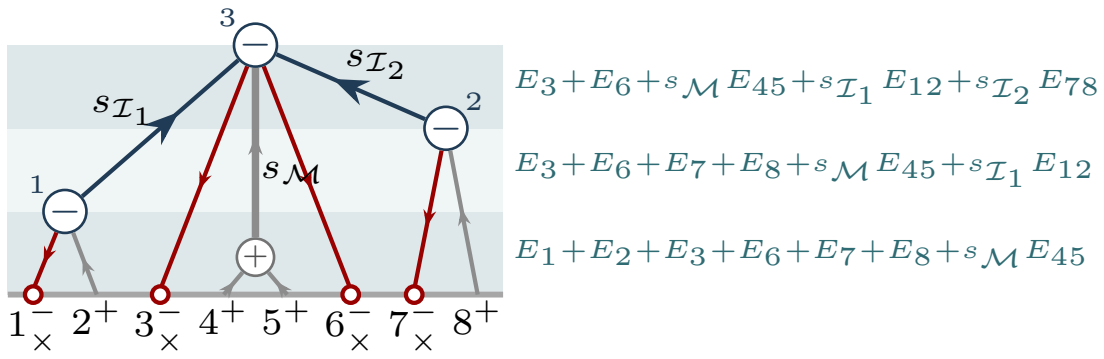
\begin{equation}
 \input{figs_prl/fig_rule_example}
 \label{eq:rule-graph}
\end{equation}
Then $V_n[S_{\zb}]$ is given as 
\begin{equation}
 {\setlength{\fboxsep}{2.5pt}\boxed{V_n[S_{\zb}]=\!\!\!\sum_{\substack{\text{trees}\\ s_{\mathcal M},s_{\mathcal I}}}\!\!\prod_\ominus\!\mathcal V_\ominus\prod_{\mathcal M}\!b_{W_{\mathcal M}}^{s_{\mathcal M}}[a^+]
 \prod_{\mathcal I}\!\frac{1}{s_{\mathcal I} E_{W_{\mathcal I}}}\!\prod_{\rm slices}\!\frac{1}{E_{\rm slice}}}}
 \label{eq:rule}
\end{equation}
where by ``trees'' we mean all possible $z$-orderings and all assignments of $\mathcal I$ and $\mathcal M$, with the words $W_{\mathcal I}$ and $W_{\mathcal M}$ collecting the legs connected below them. A two-valent $\ominus$ is nonzero only for equal helicities, so we implicitly exclude the assignments of $s_{\mathcal I}$ that are not.

To understand the energy denominators, we can further refine each graph into slices with each slice beginning and ending on consecutive $\ominus$. Each slice gives $E_{\rm slice}$, the sum of the energies of the edges it cuts: $E_i$ for a leg $i$, $s_{\mathcal M}E_{W_{\mathcal M}}$ for a
merging edge and $s_{\mathcal I}E_{W_{\mathcal I}}$ for an internal edge.

Finally, factors of $\mathcal V_\ominus$ and $b^{s_{\mathcal M}}_{W_{\mathcal M}}[a^+]$ are associated with $\ominus$ vertices and the merging edges. 

\noindent\emph{$\ominus$ vertices.} Label the arrows connecting a $\ominus$ as their words $W_{a_1},\ldots,W_{a_N}$, with $W_{o_1},W_{o_2}$ its 
outward arrows. The factor associated with each $\ominus$ is then simply,
\begin{equation}
 \begin{aligned}
 \mathcal V_{W_{o_1}W_{o_2}}&=\frac{(2ig)^{N-2}}{2}\times\frac{\langle W_{o_1}W_{o_2}\rangle^4}{\langle W_{a_1}W_{a_2}\rangle\cdots\langle W_{a_N}W_{a_1}\rangle},
 \end{aligned}
 \label{eq:vertex}
\end{equation}
We define the spinor bracket between two words as $\langle W_{a_i} W_{a_j}\rangle=\langle \lambda_{W_{a_i}} \lambda_{W_{a_j}}\rangle$.
For a word associated with an internal or merging edge, $\mathcal{I}$ and $\mathcal{M}$, carrying negative helicity,
the bracket is instead evaluated with the replacement
$\lambda_{W_{\mathcal{I}/\mathcal{M}}}
\rightarrow \bar{\lambda}_{W_{\mathcal{I}/\mathcal{M}}}$. The presence of Parke--Taylor factor in \eqref{eq:vertex} stems from $M$ in \eqref{eq:bsolution} \eqref{eq:pisolution} (see Section~\ref{sm:vtx:M}). 

\noindent\emph{Merging edges.}
A merging edge associated with the word
$W_{\mathcal M}=(i_1^+\cdots i_m^+)$ contributes
\begin{equation}
 b^{s_{\mathcal M}}_{W_{\mathcal M}}[a^+]
 =\frac{s_{\mathcal M}\,(ig)^{m-1}}{4E_{W_{\mathcal M}}}\,
 \frac{\prod_{a=1}^{m}
 \langle W_{\mathcal M}\,\bar i_a\rangle^2/E_{i_a}}
 {\prod_{a=2}^{m}
 \langle W_{\mathcal M}\,C_a\rangle
 \langle W_{\mathcal M}\,\bar C_a\rangle},
 \label{eq:bblock}
\end{equation}
where $C_a=(i_a\cdots i_m)$ is taken with positive helicity in the bracket of words, and a bar on the second word of a
bracket replaces its $\lambda$ by $\bar\lambda$, $\langle W\,\bar W'\rangle=\langle\lambda_W\,\bar\lambda_{W'}\rangle$, with
$\lambda_W\to\bar\lambda_W$ for a composite word $W$ of negative helicity.
This expression follows directly from Eq.~\eqref{eq:map}
evaluated at $z=0$.

Section~\ref{sm:mix:section} derives the rule from Eq.~\eqref{eq:central} with all negative legs cut.

\subsection{Two and three negative legs}
Both cases are derived in \ref{sm:rule:k23}. For two negative legs the graph has one $\ominus$ and one slice, and the trees differ only in the grouping $G$ of the positive legs, with its
merging edges $\mathcal M$,
\begin{equation}
 V_n[i^-_{\zb},j^-_{\zb}]=\sum_{\text{G},\{s_{\mathcal M}\}}\frac{\mathcal V_{ij}\prod_{\mathcal M}b^{s_{\mathcal M}}_{W_{\mathcal M}}[a^+]}{E_v},
 \label{eq:two-main}
\end{equation}
with $E_v$ the sum of $E$ over the external legs at the $\ominus$ and of $sE$ over its merging edges. With Eq.~\eqref{eq:flip-sum}, it agrees with
Ref.~\cite{BeyondDisc} at $n=4$ and Ref.~\cite{Nabavi} for all $n$.

For three negative legs, $(1^-2^-3^-4^+\cdots n^+)$, the graph has two $\ominus$ joined by one internal edge, and the trees differ only in its
word $W_{\mathcal I}$ and helicity $s_{\mathcal I}$ and in the groupings $G_t$ and $G_h$ at $\ominus_t$ and $\ominus_h$, the $\ominus$ vertices at the tail and the head of $\mathcal I$. The lower $\ominus_t$ holds one
negative leg and the upper $\ominus_h$ the other two. With $E_t$ and
$E_h$ defined at $\ominus_t$ and $\ominus_h$ as $E_v$ in Eq.~\eqref{eq:two-main},
\begin{equation}
 \begin{aligned}
 &V_n[1^-_{\zb},2^-_{\zb},3^-_{\zb}]\\
 &=\sum_{W_{\mathcal I},s_{\mathcal I}}\sum_{G_t,G_h,\{s_{\mathcal M}\}}\frac{\mathcal V_{\ominus_t}\mathcal V_{\ominus_h}\prod_{\mathcal M}b^{s_{\mathcal M}}_{W_{\mathcal M}}[a^+]}
 {s_{\mathcal I}E_{W_{\mathcal I}}\,(E_t+E_h)\,(E_h+s_{\mathcal I}E_{W_{\mathcal I}})},
 \end{aligned}
 \label{eq:three-main}
\end{equation}
where $W_{\mathcal I}$ runs over $(2)$, $(3),(34),\ldots,(34\cdots n)$ and $(1),(n1),\ldots,(4\cdots n1)$. At $n=6$, with $P$ the
relabeling $i\mapsto4-i$ (mod $6$),
\begin{equation}
 V_6[1^-_{\zb},2^-_{\zb},3^-_{\zb}]=\mathcal T_2+(1+P)\bigl(\mathcal T_3+\mathcal T_{34}+\mathcal T_{345}+\mathcal T_{3456}\bigr),
 \label{eq:k3-n5-sum}
\end{equation}
with $\mathcal T_{W_{\mathcal I}}$ collecting the terms with $W_{\mathcal I}$. For $W_{\mathcal I}=(34)$,
\begin{equation}
 \mathcal T_{34}=\sum_{G_t,G_h}\mathcal T^{G_t|G_h}_{34}=\mathcal T^{(4)|(5)(6)}_{34}+\mathcal T^{(4)|(56)}_{34},
 \label{eq:k3-n6-34}
\end{equation}
with $\mathcal T^{G_t|G_h}_{W_{\mathcal I}}$ the term of $G_t$ and $G_h$, summed over $s_{\mathcal I}$ and $s_{\mathcal M}$ (the other $W_{\mathcal I}$ and all $73$ terms
in Sec.~\ref{sm:rule:n6}). For $G_t=(4)$ and $G_h=(56)$, with the brackets of words of Sec.~\ref{sec:general}, in which $(34)$ carries the
helicity $s_{\mathcal I}$ and $(56)$ carries $s_{\mathcal M}$,
\begin{equation}
 \begin{aligned}
 &\mathcal T^{(4)|(56)}_{34}=\sum_{s_{\mathcal I},s_{\mathcal M}}\input{figs_prl/inline_n6_tree34}\\
 &=\sum_{s_{\mathcal I},s_{\mathcal M}}\underbrace{\frac{1}{s_{\mathcal I}E_{34}}}_{\text{internal edge}}\underbrace{\frac{1}{E_h\!+\!s_{\mathcal I}E_{34}}}_{\text{slice}}\underbrace{\frac{1}{E_t\!+\!E_h}}_{\text{slice}}\\
 &\quad\times\underbrace{\frac{(2ig)^2}{2}\frac{\langle12\rangle^4}{\langle12\rangle\langle2\,(34)\rangle\langle(34)(56)\rangle\langle(56)\,1\rangle}}_{\ominus_h\colon\ \mathcal V_{12}}\\
 &\quad\times\underbrace{\frac{s_{\mathcal M}\,ig\langle(56)\,\bar5\rangle^2\langle(56)\,\bar6\rangle}{4E_{56}E_5E_6\langle(56)\,6\rangle}}_{\mathcal M\colon\ b^{s_{\mathcal M}}_{56}}
 \underbrace{\frac{2ig}{2}\frac{\langle(34)\,3\rangle^4}{\langle(34)\,3\rangle\langle34\rangle\langle4\,(34)\rangle}}_{\ominus_t\colon\ \mathcal V_{3(34)}},
 \end{aligned}
 \label{eq:rule-n5}
\end{equation}
with $E_t=E_3+E_4$ and $E_h=E_1+E_2+s_{\mathcal M}E_{56}$.
From $k=4$ on, we need to consider the trees with different $z$-orderings (Sec.~\ref{sm:rule:k4}).
\paragraph{Flat-space limit.}
As the total-energy pole at $E_T=\sum_iE_i=0$, the sum of all external energies, is entirely contained in $V_n[S_{\zb}]$, its residue, expected to be the flat space amplitude~\cite{Raju}, is simply given by 
\[
 \begin{aligned}
 \sum_{s_{\mathcal I}}\!\!\frac{\mathcal N_{s_{\mathcal I}}}{s_{\mathcal I}E_{W_{\mathcal I}}(E_h{+}s_{\mathcal I}E_{W_{\mathcal I}})}
 &\!=\!\!\frac{\!(1{-}\tfrac{E_h}{E_{W_{\mathcal I}}})\mathcal N_+
        {+}(1{+}\tfrac{E_h}{E_{W_{\mathcal I}}})\mathcal N_-}{Q_{W_{\mathcal I}}^2}\!.
 \end{aligned}
\]
with $Q_{W_{\mathcal I}}^2=E_{W_{\mathcal I}}^2-E_h^2$. The internal spinors $\lambda_{W_{\mathcal I}}$ and $\bar\lambda_{W_{\mathcal I}}$ are proportional to
$Q_{W_{\mathcal I}}|\eta_\pm]$ for two choices of the reference spinor, so each
helicity-dependent numerator is a product of CSW MHV vertices.
In the NMHV sector, summing the allowed partitions cancels the additional spinor-pole terms and
reorganizes the weighted products with coefficients $1\mp E_h/E_{W_{\mathcal I}}$
into the standard CSW sum with a common reference spinor, up to the
overall normalization fixed by the MHV sector~\cite{CSW}.
\section{Conclusion}

In this paper, we identified that the organizing principle behind Eq.~\eqref{eq:split}, which separates the wavefunction coefficient into chiral contacts and their iterative trees, is the expansion around the generalized self-dual solution. By linearizing the self-dual evolution via field redefinition and tracking the transformed boundary data, we obtain explicit MHV rules for the chiral contacts that enter the wavefunction.

\section*{Acknowledgments}
Y.-t. Huang and Y. Liu are supported by the National Science and Technology Council (NSTC) of Taiwan, Grant No. 112-2628-M-002-003-MY3 and
114-2923-M-002-011-MY5.
C.-K. Kuo and J. Mei are funded by the European Union (ERC, UNIVERSE PLUS, 101118787). Views and opinions expressed are, however, those of the author(s) only and do not necessarily reflect those of the European Union or the European Research Council Executive Agency. Neither the European Union nor the granting authority can be held responsible for them. The authors used AI tools, including Codex (OpenAI) and Claude (Anthropic), for assistance with literature searches, exploratory calculations, coding, developing and checking arguments, and language editing. The authors independently verified all results and arguments and take full responsibility for the scientific content of this work.

\label{page:lastletter}

\clearpage

\clearpage
\ifaps\onecolumngrid\else\onecolumn\fi
\setcounter{section}{0}
\setcounter{subsection}{0}
\setcounter{equation}{0}
\setcounter{table}{0}
\setcounter{page}{1}
\renewcommand{\thesection}{S\arabic{section}}
\renewcommand{\thesubsection}{\thesection.\arabic{subsection}}
\renewcommand{\theequation}{S\arabic{equation}}
\renewcommand{\thetable}{S\arabic{table}}
\renewcommand{\thepage}{S\arabic{page}}
\renewcommand{\theHsection}{supp.\arabic{section}}
\renewcommand{\theHequation}{supp.\arabic{equation}}
\begin{center}
 {\Large\bfseries Supplemental Material\par}
\end{center}

\makeatletter\def\p@subsection{}\makeatother
\section{Wick rotation, finite parts and chiral propagators}
\label{sm:rk:section}

\subsection*{de Sitter and AdS from Euclidean flat space}

The Lorentzian Poincar\'e-patch metrics are
\[
 \begin{aligned}
 ds_{\rm dS}^2&=\frac{L_{\rm dS}^2}{\eta^2}
   (-\dd\eta^2+\dd\mathbf x^2), &&\eta<0,\\
 ds_{\rm AdS}^2&=\frac{L_{\rm AdS}^2}{z^2}
   (\dd z^2-\dd t^2+\dd\mathbf x_{\parallel}^2), &&z>0.
 \end{aligned}
\]
Classical Weyl invariance of four-dimensional Yang--Mills theory
removes the scale factors. The de Sitter problem becomes a temporal
flat half-space with spacelike boundary $\eta=0$, whereas AdS becomes
a spatial flat half-space with timelike boundary $z=0$.

After this rescaling, the de Sitter wavefunctional with weight
$e^{iS_{\rm L}}$ is continued from the Bunch--Davies past contour
$\eta\to-\infty(1-i\epsilon)$ by $\eta=iz$. The contour runs from
$z=\infty$ to $0$, giving $iS_{\rm L}\to-S_{\rm E}$ and taking the
transverse wavefunction saddle $e^{iE\eta}$ to $e^{-Ez}$~\cite{AnninosBD}.
For AdS, one instead rotates the boundary time $t=-i\tau$, retaining
$z$ as a spatial radial coordinate. Both routes give the same
Euclidean half-space action and the Dirichlet problem with fixed
boundary data and interior regularity. Its transverse modes decay as
$e^{-Ez}$, where $E$ is the norm of the three Euclidean boundary momenta.

At tree level, the common on-shell functional $e^{-S_{\rm E,cl}[a]}$
gives the de Sitter wavefunction or the Euclidean AdS generating
functional: $a$ is respectively a final field configuration or a
boundary source. AdS current correlators follow by source
differentiation, while de Sitter field correlators require averaging
with $|\Psi_{\rm BD}[a]|^2$~\cite{HarlowStanford}. The growing modes of
$G_{\rm ch}$ are auxiliary; the sewings restore the physical
prescription in either interpretation.

\subsection*{Chiral propagators and finite part}
Recall the chiral propagator for vectors, compared to conventional physical propagator, is given by, 
\begin{align}
 G_{{\rm ch},ab}(P;z,w)
 &=-\frac{\epsilon_a^+\epsilon_b^-}{4E}
   [e^{-E|z-w|}-e^{-E(z+w)}]\notag\\
 &\quad+\frac{\epsilon_a^-\epsilon_b^+}{4E}
   [e^{E|z-w|}-e^{E(z+w)}]
   +\frac{P_aP_b}{E^2}\min(z,w),\notag\\
 G_{{\rm phys},ab}(P;z,w)
 &=-\frac{\epsilon_a^+\epsilon_b^-+\epsilon_a^-\epsilon_b^+}{4E}
   [e^{-E|z-w|}-e^{-E(z+w)}]
   +\frac{P_aP_b}{E^2}\min(z,w).
 \label{sm:rk:kernels}
\end{align}
Subtracting the two lines gives the factorized difference $(G_{\rm phys}-G_{\rm ch})_{ab}$ of
Sec.~\ref{sec:kernel:sewing}, with $d_Ed_E$ of Eq.~\eqref{eq:Gdifference}. Note that unlike the physical propagator, the negative helicity mode (second line) grows as $z\rightarrow \infty$. Since we are simply separating $G_{\rm phys}=G_{\rm ch}+(G_{\rm phys}-G_{\rm ch})$, the divergence from $G_{\rm ch}$ will cancel against that of $d_Ed_E$. Thus we simply need to consistently extract the finite piece.

At fixed word length every current
$A_{{\rm ch},W}(z)$ is built from the waves $e^{-E_iz}$ and the kernel $G_{\rm ch}$, so it and the integrand above are
finite sums of polynomials times exponentials, $f(w)=\sum_{\rho,m}f_{\rho,m}\,w^m e^{\rho w}$. Since
the negative-helicity part of $G_{\rm ch}$ grows as $e^{E_Ww}$ for $w>z$, the integrand contains terms with $\rho>0$
(growing) and $\rho=0$ (polynomial). Both make the integral to $w=\infty$ diverge. Cut the integral at $w=\Lambda$. For a growing term, $\rho>0$,
\begin{equation}
 \int_0^\Lambda\!\dd w\,w^m e^{\rho w}
 =e^{\rho\Lambda}\sum_{k=0}^m\frac{(-1)^{m-k}\,m!}{k!\,\rho^{m-k+1}}\,\Lambda^k-\frac{(-1)^m\,m!}{\rho^{m+1}},
 \label{sm:rk:cutoff}
\end{equation}
and for the polynomial sector $\int_0^\Lambda\dd w\,w^m=\Lambda^{m+1}/(m+1)$. The finite part drops every term that
depends on $\Lambda$, the terms $e^{\rho\Lambda}\Lambda^k$ with $k\geq0$ and the powers $\Lambda^n$ with $n\geq1$, and keeps
the $\Lambda$-independent constant. For a decaying term, $\rho<0$, the $\Lambda$-dependent terms vanish as
$\Lambda\to\infty$, so nothing is dropped. In all cases
\begin{equation}
 \operatorname{FP}\!\int_0^\infty \dd w\,w^m e^{\rho w}
 =-\frac{(-1)^{m}\,m!}{\rho^{m+1}}\quad(\rho\not\equiv0),
 \qquad
 \operatorname{FP}\!\int_0^\infty \dd w\,w^m=0,
 \label{sm:rk:fp}
\end{equation}
which for $\rho\neq0$ is also the analytic continuation from $\rho<0$. The same rule defines $[f]_\infty=f_{0,0}$: of
$f(\Lambda)$ at large $\Lambda$ it keeps only the $\Lambda$-independent constant. With the cutoff,
$\int_0^\Lambda\dd w\,f'(w)=f(\Lambda)-f(0)$, and keeping the $\Lambda$-independent part gives the integration-by-parts identity used in the Letter:
\begin{equation}
 \operatorname{FP}\!\int_0^\infty \dd z\,f'(z)
 =-\sum_{\rho\not\equiv0}f_{\rho,0}
 =f_{0,0}-f(0)=[f]_\infty-f(0).
 \label{sm:rk:ibp}
\end{equation}

Calculations are performed at generic momenta, where the energies of external legs and of
consecutive words have no accidental rational linear relations. In particular, a product
of currents of proper subwords of a word $W$ cannot acquire the energy $\pm E_W$ of the homogeneous solutions for $W$.

\subsection*{Polarization of the growing term.}
The source $(S'[A_{\rm ch}])_W(w)$ encodes the joining of shorter currents at a single Yang--Mills vertex, with these currents recursively generated from the one-letter waves in $K$ via Eq.~\eqref{eq:classical-recursions}.
For a composite word $|W|\geq2$, 
\begin{equation}
 A_W(z)=-4\operatorname{FP}\!\int_0^\infty \dd w\,
 G_{\rm ch}(P_W;z,w)(S'[A_{\rm ch}])_W(w)
 =\sum_{\rm trees}\input{figs_prl/inline_current_tree}.
 \label{sm:rk:composite-response}
\end{equation}
The sum runs over planar trees with the Yang--Mills vertices (dots) and internal lines $4G_{\rm ch}$,
the external legs of $W$ at $z=0$ representing the one-letter waves in $K$, and the open leg at height $z$. Contracting $A_{W_r}$ with the root's wave
$\epsilon_re^{-E_rw}$ and integrating over $w$ attaches $r$ as an ordinary external leg at that vertex and closes the
tree. Every tree of $V_n$ arises once in this way, which is why Eq.~\eqref{eq:root} is a representation of
the tree sum by its root.
The transverse component of the source term
$(S'[A_{\rm ch}])_W(w)$ can be expressed as a sum of
terms of the form
$[f_+\epsilon_P^+ + f_-\epsilon_P^-]e^{-\rho w}$,
where $P=P_W$, $E=|P|$, and $\rho$ denotes a sum
of energies associated with some shorter-word currents.
Using $\epsilon^+\cdot\epsilon^-=-2$ and $\epsilon^\pm\cdot\epsilon^\pm=0$, every term in $(S'[A_{\rm ch}])_W(w)$ in \eqref{sm:rk:composite-response} gives
\begin{align}
 \operatorname{FP}\!\int_0^\infty \dd w\,
 G_{\rm ch}(P;z,w)\epsilon^{+}_{P}e^{-\rho w}
 &=\epsilon^{+}_{P}
       \frac{e^{-Ez}-e^{-\rho z}}{\rho^2-E^2},\notag\\
 \operatorname{FP}\!\int_0^\infty \dd w\,
 G_{\rm ch}(P;z,w)\epsilon^{-}_{P}e^{-\rho w}
 &=\epsilon^{-}_{P}
       \frac{e^{Ez}-e^{-\rho z}}{\rho^2-E^2}.
 \label{sm:rk:helicity-convolutions}
\end{align}
The $e^{Ez}$ term of $A_W$, $\bigl[e^{-Ez}A_W(z)\bigr]_\infty$ in the notation of Eq.~\eqref{eq:root}, is therefore the combination of
$-4f_-\epsilon^{-}_{P}/(\rho^2-E^2)$ which all lies along
$\epsilon^{-}_{P_W}$. This calculation plays an important role in showing that $V_n$ vanishes for all-plus legs,
Eq.~\eqref{eq:allplus}. The longitudinal propagator, which gives combination of $(1-e^{-\rho z})/\rho^2$ for $\rho\ne0$,
supplies no $e^{Ez}$ term.

\section{Parallel transport and the linearizing field redefinition}
\label{app:linearizing-map}
We construct the linearizing field redefinition from a gauge
transformation that trivializes the self-dual connection along complex
null two-planes.

On complexified Euclidean four-space, we use the self-duality convention
\begin{equation}
 F=*F.
 \label{sm:wf:covariant-sd}
\end{equation}
Choose constant complex vectors $\ell^\mu$ and $t^\mu$ spanning a
totally null two-plane whose tangent bivector is anti-self-dual:
\begin{equation}
 \ell^2=t^2=\ell\cdot t=0,\qquad
 Q^{\mu\nu}=\ell^\mu t^\nu-t^\mu\ell^\nu,\qquad *Q=-Q.
 \label{sm:wf:null-plane}
\end{equation}
In compatible spinor conventions for the complexified spin group
$SL(2,\mathbb{C})\times SL(2,\mathbb{C})$, one may take
$\ell=\lambda\tilde{\rho}$ and $t=\lambda\tilde{\lambda}$, with the two
tilded spinors linearly independent. Projecting the covariant derivatives along the null directions one has, 
\begin{equation}
 L=\ell^\mu D_\mu,\qquad T=t^\mu D_\mu.
 \label{sm:wf:covariant-pair}
\end{equation}
Orthogonality of self-dual and anti-self-dual two-forms gives
\begin{equation}
 [L,T]=g\ell^\mu t^\nu F_{\mu\nu}
       =\frac g2Q^{\mu\nu}F_{\mu\nu}=0.
 \label{sm:wf:covariant-flatness}
\end{equation}
Thus requiring the commutativity for the full family of such planes is
equivalent to self-duality. This is the covariant Lax description of
self-dual Yang--Mills theory
\cite{WolfTwistors,AdamoMasonSharmaSD}.

For each selected plane, flatness guarantees a local complex gauge
transformation $U$ satisfying
\begin{equation}
 U^{-1}LU=\ell\cdot\partial,\qquad
 U^{-1}TU=t\cdot\partial.
 \label{sm:wf:trivialization}
\end{equation}
Fix a base point $x_0$ on the plane and normalize
$U(x_0,x_0)=\mathbf1$. A path $\gamma$ from $x_0$ to $x$ can be
parameterized by
$x^\mu(\tau)=x_0^\mu+\xi(\tau)\ell^\mu+\eta(\tau)t^\mu$,
with tangent $\dot x^\mu=\dot\xi\,\ell^\mu+\dot\eta\,t^\mu$.
The transformation is then obtained by parallel transport:
\begin{equation}
 \frac{dU}{d\tau}
 =-g\bigl[\dot\xi\,\ell\cdot A+\dot\eta\,t\cdot A\bigr]U,
 \qquad
 U(x,x_0)=\mathcal P\exp\!\left[-g\int_\gamma A_\mu\,dx^\mu\right].
 \label{sm:wf:parallel-transport}
\end{equation}
The gauge field is evaluated along $\gamma$, with later points
multiplying on the left. Within a simply connected patch of the plane,
flatness makes the result independent of the path between the endpoints.

\paragraph{Radial gauge and a spatial Wilson-line prescription.}
Write $x^\mu=(z,x^i)$, take $\epsilon_{z123}=+1$, and impose
$A_z=0$. On a self-dual background, flatness makes parallel
transport within each null plane independent of the path between
fixed endpoints. We choose straight contours along the spatial
null direction of each plane,
\begin{equation}
 \ell^\mu=(0,\ell_\alpha),\qquad
 \ell_\alpha=
 \left(\frac{1-u^2}{2},\frac{i(1+u^2)}2,-u\right).
 \label{sm:wf:explicit-vectors}
\end{equation}
These contours remain on a fixed radial slice. Their normalization
is fixed by the Fourier prescription below, which also defines the
spatial Wilson line away from self-duality. On each radial slice,
we therefore solve
\begin{equation}
 \bigl(\ell_\alpha\cdot\nabla+g\ell_\alpha\cdot A\bigr)U_\alpha=0,
 \qquad (U_\alpha)_\varnothing=1.
 \label{sm:frame}
\end{equation}
Its homogeneous freedom is fixed by the Fourier prescription
\begin{equation}
 (\ell_\alpha\cdot\nabla)^{-1}e^{iP\cdot x}
 =\frac{e^{iP\cdot x}}{i\ell_\alpha\cdot P},
 \label{sm:wf:inverse-prescription}
\end{equation}
with no additional homogeneous coefficients at nonempty words.
This prescription defines the formal spatial Wilson line
\begin{equation}
 U_\alpha(x,z)=\mathcal P\exp\!\left[
 -g\int_{-\infty}^{0}d\tau\,
 \ell_\alpha\cdot A(x+\tau\ell_\alpha,z)\right].
 \label{sm:wf:spatial-wilson-line}
\end{equation}

Expand the gauge field and the Wilson line in the same ordered
words,
\[
 \begin{aligned}
 A(x,z)
 &=\sum_{W\ne\varnothing}
 J_WT_W A_W(z)e^{iP_W\cdot x},\\
 U_\alpha(x,z)
 &=1+\sum_{W\ne\varnothing}
 J_WT_W(U_\alpha)_W(z)e^{iP_W\cdot x}.
 \end{aligned}
\]
The spatial dependence of each term is carried by its Fourier
factor, while its coefficient depends only on $z$.
To obtain the coefficients directly from
\eqref{sm:wf:spatial-wilson-line}, separate the latest insertion from
the preceding transport. With the latest insertion multiplying on
the left, this gives 
\[
 U_\alpha(x,z)=1-g\int_{-\infty}^{0}d\tau\,
 \bigl[\ell_\alpha\cdot A(x+\tau\ell_\alpha,z)\bigr]
 U_\alpha(x+\tau\ell_\alpha,z).
\]

Substituting Fourier expansions into this integral equation,
a term associated with the word $C$ in $A$ carries the phase
$e^{iP_C\cdot(x+\tau\ell_\alpha)}$, while a term associated with
the word $D$ in $U_\alpha$ carries
$e^{iP_D\cdot(x+\tau\ell_\alpha)}$.
The coefficients $A_C(z)$ and $(U_\alpha)_D(z)$ are unchanged
by the shift, since the contour remains at fixed $z$.
Their product contributes to the concatenated word $W=CD$.
Using $P_C+P_D=P_W$, its Fourier phase becomes
\[
 \begin{aligned}
 e^{iP_C\cdot(x+\tau\ell_\alpha)}
 e^{iP_D\cdot(x+\tau\ell_\alpha)}
 &=e^{iP_W\cdot(x+\tau\ell_\alpha)}\\
 &=e^{iP_W\cdot x}\,
   e^{i\tau\ell_\alpha\cdot P_W}.
 \end{aligned}
\]
Thus, extracting the coefficient of $J_WT_We^{iP_W\cdot x}$
leaves the second exponential inside the line integral.

All line integrals are understood through the Fourier prescription
\eqref{sm:wf:inverse-prescription}. In particular,
\[
 \int_{-\infty}^{\tau_*}d\tau\,e^{iq\tau}
 =\frac{e^{iq\tau_*}}{iq},\qquad q\ne0,
\]
with no homogeneous addition.
Summing over consecutive splittings of a nonempty word $W$
therefore yields
\begin{equation}
 \begin{aligned}
 (U_\alpha)_W
 &=-g\sum_{W=CD,\,C\ne\varnothing}
 (\ell_\alpha\cdot A_C)(U_\alpha)_D
 \int_{-\infty}^{0}d\tau\,
 e^{i\tau\ell_\alpha\cdot P_W}\\
 &=\frac{ig}{\ell_\alpha\cdot P_W}
 \sum_{W=CD,\,C\ne\varnothing}
 (\ell_\alpha\cdot A_C)(U_\alpha)_D.
 \end{aligned}
 \label{sm:frame-recursion}
\end{equation}
The factor $ig$ follows from $-g/i=ig$. The suffix $D$ may be
empty because the preceding Wilson line includes its identity
term; in that case, $P_D=0$ and $(U_\alpha)_D=1$, so its Fourier
factor is unity.

Iterating this recursion gives the explicit word expansion.
The origin of its denominators is also clear from the ordered
integrals. A term with $m$ insertions partitions the word into
consecutive nonempty blocks $W=B_1\cdots B_m$.
Set $q_j=\ell_\alpha\cdot P_{B_j}$. With the latest insertion at
$\tau_1$, the corresponding integral is
\[
 \begin{aligned}
 I_m(q_1,\ldots,q_m)
 &=
 \int_{-\infty}^{0}d\tau_1
 \int_{-\infty}^{\tau_1}d\tau_2\cdots
 \int_{-\infty}^{\tau_{m-1}}d\tau_m\,
 e^{i\sum_{j=1}^m q_j\tau_j}\\
 &=\prod_{j=1}^m\frac{1}{i(q_j+\cdots+q_m)}
 =\prod_{j=1}^m
 \frac{1}{i\,\ell_\alpha\cdot P_{B_j\cdots B_m}}.
 \end{aligned}
\]
Integrating the innermost variable $\tau_m$ first gives
$e^{iq_m\tau_{m-1}}/(iq_m)$, so the next integration carries
$q_{m-1}+q_m$. Continuing outward produces the successive suffix
momenta. Each partition contributes
$(-g)^m I_m\prod_{j=1}^m(\ell_\alpha\cdot A_{B_j})$.
Using $(-g)^m/i^m=(ig)^m$ and summing over partitions therefore gives
\begin{equation}
 (U_\alpha)_W=
 \sum_{W=B_1\cdots B_m}(ig)^m
 \frac{\displaystyle\prod_{j=1}^m
       (\ell_\alpha\cdot A_{B_j})}
      {\displaystyle\prod_{j=1}^m
       (\ell_\alpha\cdot P_{B_j\cdots B_m})}.
 \label{sm:wf:frame-expansion}
\end{equation}
Products retain their displayed order.

Every term in \eqref{sm:wf:frame-expansion} contains the common
denominator $\ell_\alpha\cdot P_W$. The coefficient of this pole
will provide the linearizing field variable because its radial
evolution is free. To establish this, consider a self-dual
background and introduce the second transport operator,
\[
 T_\alpha
 =\partial_z-i\bigl(m_\alpha\cdot\nabla
                   +g m_\alpha\cdot A\bigr),
 \qquad m_\alpha=(u,-iu,1).
\]
The spatially prescribed $U_\alpha$ also satisfies
$T_\alpha U_\alpha=0$. Indeed, commutativity gives
$L_\alpha(T_\alpha U_\alpha)=0$, while
$T_\alpha U_\alpha$ has vanishing empty-word coefficient.
The same Fourier prescription then fixes this homogeneous
solution to zero. At word $W$, the second transport equation
therefore reads
\[
 (\partial_z+m_\alpha\cdot P_W)(U_\alpha)_W
 =
 ig\sum_{W=CD,\,C\ne\varnothing}
 (m_\alpha\cdot A_C)(U_\alpha)_D.
\]
Every suffix $D$ on the right is proper or empty. For generic
momenta, the poles of $(U_\alpha)_D$ do not coincide with the
full-word pole $\ell_\alpha\cdot P_W=0$, so the entire
right-hand side is regular there. Multiplying the equation by
$\ell_\alpha\cdot P_W$ and taking the pole limit thus removes
the nonlinear source.

The two zeros $u_W^\pm$ of
$\ell_\alpha\cdot P_W$ select the two helicity directions:
at either zero, $\ell_\alpha$ is null and transverse to $P_W$.
We write $\alpha_W^\pm=(1,u_W^\pm)$ and label the zeros so that
$\ell_{\alpha_W^\pm}=\nu_W^\pm\epsilon_{P_W}^{\mp}$.
Using $\ell_\alpha\times m_\alpha=i\ell_\alpha$ and the
helicity convention of the Letter, this labeling gives
$m_{\alpha_W^\pm}\cdot P_W=\pm E_W$, where $E_W=|P_W|$.
We therefore define
\begin{equation}
 b_W^\pm[A]=\mp\frac{1}{2ig\,\nu_W^\pm}
 \lim_{u\to u_W^\pm}
 \bigl(\ell_\alpha\cdot P_W\bigr)(U_\alpha)_W.
 \label{sm:wf:normalized-residue}
\end{equation}
Since the pole locations and normalization are independent
of $z$, the preceding argument gives
\[
 (\partial_z\pm E_W)b_W^\pm[A]=0
 \qquad\text{on a self-dual background}.
\]
Thus the normalized pole coefficient supplies a nonlinear
completion of the helicity variable whose self-dual evolution
is linear.

The definition \eqref{sm:wf:normalized-residue} uses only the
spatially prescribed $U_\alpha$ and therefore also applies
away from self-duality. Its explicit form follows directly
from \eqref{sm:wf:frame-expansion}: multiplication by
$\ell_\alpha\cdot P_W$ cancels the $j=1$ denominator.
Each term then contains $m$ factors of $\ell_\alpha$ in the
numerator and $m-1$ in the denominator. Substituting
$\ell_\alpha=\nu_W^\pm\epsilon_{P_W}^{\mp}$ leaves one overall
factor of $\nu_W^\pm$, which cancels against the normalization
in \eqref{sm:wf:normalized-residue}, reproducing
Eq.~\eqref{eq:map}. The overall factor is chosen so that
the linear term is
$\mp\tfrac{1}{2}\epsilon_{P_W}^{\mp}\cdot A_W$.

\subsection*{Field redefinition on the boundary and vertex matrix $M_{W_aW_b}$}
\label{sm:mix:integral}

\emph{Field redefinition on the boundary} For each word, Eqs.~\eqref{eq:canonical-equations} are
first order, so each needs one boundary
condition. For physical boundary waves, $b(0)=b[a]$ at $z=0$, with $A_{(i)}(0)=\epsilon_i^{h_i}$ and $A_W(0)=0$ for $|W|\geq2$, so
Eq.~\eqref{eq:map} at $z=0$ gives, for $W=(i_1\cdots i_{|W|})$,
\begin{equation}
 b^\pm_W[a]=\mp\frac12\,\bigl(\epsilon^{\mp}_{P_W}\cdot\epsilon_{i_1}^{h_{i_1}}\bigr)
 \prod_{q=2}^{|W|}\frac{ig\,\epsilon^{\mp}_{P_W}\cdot\epsilon_{i_q}^{h_{i_q}}}
 {\epsilon^{\mp}_{P_W}\cdot P_{i_q\cdots i_{|W|}}}.
 \label{eq:bdata}
\end{equation}
If $W$ contains a cut leg $i$, its wave $\epsilon_i^-d_{E_i}$ vanishes at $z=0$, so $b_W[a]=0$. A merging edge therefore
consists of consecutive positive legs only. With the symmetric vector
$v(\alpha\beta)=\tfrac12\,\alpha\boldsymbol\sigma\beta$ of two spinors, built from the $\boldsymbol\sigma$ of Sec.~\ref{sec:kernel}, so that $\ell_\alpha=v(\alpha\alpha)$ in Eq.~\eqref{sm:wf:explicit-vectors}, the polarizations are
$\epsilon_{P_W}^{\mp}=v(\sigma_W^\pm\sigma_W^\pm)/E_W$, with $\sigma^+_W=\lambda_W$ and $\sigma^-_W=\bar\lambda_W$, the momenta $P_W=v(\lambda_W\bar\lambda_W)$, and
$v(\alpha\alpha)\cdot v(\beta\gamma)=-\frac12\langle\alpha\beta\rangle\langle\alpha\gamma\rangle$.
For a merging edge of positive legs, with the word $W$ in a bracket standing for $\sigma^\pm_W$ as in the bracket of words of Sec.~\ref{sec:general}, these identities give
$\epsilon^{\mp}_{P_W}\cdot\epsilon^+_i=-\langle W\,\bar\lambda_i\rangle^2/(2E_WE_i)$ and
$\epsilon^{\mp}_{P_W}\cdot P_C=-\langle W\,\lambda_C\rangle\langle W\,\bar\lambda_C\rangle/(2E_W)$ for each suffix $C$ of $W$.
Substituting these identities into Eq.~\eqref{eq:bdata} gives Eq.~\eqref{eq:bblock}.

\emph{The vertex matrix.} An arrow of the graph carries the $\Pi_b$ whose field label has its momentum flowing into the
vertex: $\Pi_{b,(i)}$ for an arrow to a leg $i$, and $\Pi_{b,\bar W_{\mathcal I}}$ at the tail of an internal edge with word
$W_{\mathcal I}$. Below we name the arrows by these field labels. We derive the matrix $M_{W_aW_b}[b]$, Eq.~\eqref{sm:vtx:M},
whose Parke--Taylor coefficient is $\mathcal V$ of Eq.~\eqref{eq:vertex}. The arrow $W_a$ pairs with $b_{\bar W_a}$ in
Eq.~\eqref{eq:transformed-action}. As for every barred label, $\bar W_a$ has the momentum flipped, $P_{\bar W_a}=-P_{W_a}$, so by momentum
conservation its legs are those not in $W_a$, e.g.\ $\bar W_a=W_i$ for the arrow $(i)$. The arrow takes the helicity, energy and spinor
of this $b$, $s_{W_a}:=s_{\bar W_a}$, $E_{W_a}:=|P_{\bar W_a}|$ and $\sigma_{W_a}:=\sigma_{\bar W_a}^{s_{W_a}}$. The
incoming edges, the $b$ of $M_{W_aW_b}[b]$, split the two cyclic gaps between $W_a$ and $W_b$ into words. An empty gap contributes no
edge. The arrows $W_a,W_b$ and these words, in cyclic order, are the $N\geq2$ edges $W_1,\ldots,W_N$ summed over in
Eq.~\eqref{sm:vtx:M}. On the boundary term $b^{(0)}_W(z)=b_W[a^+]e^{-s_WE_Wz}$ of Eq.~\eqref{eq:bsolution} the incoming edges are the
merging edges. The matrix is symmetric,
$M_{W_aW_b}=M_{W_bW_a}$, which gives the factor $4$ of the first equation of~\eqref{eq:canonical-equations}.
Its coefficients depend on momenta, not on $b$, so $\partial M_{W_aW_b}/\partial b_W$ at $b^{(0)}$ is the
same sum over the $(W_1,\ldots,W_N)$ that contain the incoming edge $W$, with the weight $b_W$ removed: it leaves
the edge $W$ with spinor $\sigma_W^{s_W}$, the head of an internal edge
(Sec.~\ref{sm:rule:counting}).

\emph{Two arrows $(W_a,W_b)$.} The $b$-independent part of $M_{W_aW_b}[b]=(\mathcal J_b\bar{\mathcal J}_b)_{W_aW_b}$ comes from that
of $\mathcal J_b$, the single-word term of Eq.~\eqref{eq:map},
$b_W^\pm\supset\mp\frac12\,\epsilon_{P_W}^{\mp}\cdot A_W$. It pairs an arrow $W_a$ with the complementary arrow
$W_b$, $P_{\bar W_b}=-P_{\bar W_a}$, so it is present only if $W_a,W_b$ exhaust the word. With the identities above,
\[
 M_{W_aW_b}\supset\frac{s_{W_a}s_{W_b}}{4}\,\epsilon^{-s_{W_a}}_{P_{\bar W_a}}\cdot\epsilon^{-s_{W_b}}_{P_{\bar W_b}}
 =-\frac{s_{W_a}s_{W_b}\langle W_aW_b\rangle^2}{8E_{W_a}E_{W_b}},
\]
which is Eq.~\eqref{sm:vtx:M} at $N=2$, with only the two arrows $(W_a,W_b)$ and
$\mathcal V_{W_aW_b}(W_a,W_b)=-\frac12\langle W_aW_b\rangle^2$. It is nonzero only for
$s_{W_a}=s_{W_b}$: since $P_{\bar W_b}=-P_{\bar W_a}$, $\sigma^{\mp}_{\bar W_b}\propto\sigma^{\pm}_{\bar W_a}$. For the arrow of a negative leg $i$, $\bar W_a=W_i$, $s_{W_a}=-1$ and
$\sigma_{W_a}=\lambda_i$. For a one-letter word $W_{\mathcal I}=(\kappa)$ the two arrows $(\kappa,W_{\mathcal I})$, with $W_{\mathcal I}$ carrying $s_{\mathcal I}$ in the brackets, give the
two-valent vertex
\begin{equation}
 \mathcal V_{\kappa(\kappa)}(W_{\mathcal I},\kappa)=-\tfrac12\langle\kappa\,W_{\mathcal I}\rangle^2.
 \label{sm:mix:bivalent}
\end{equation}
It vanishes for $s_{\mathcal I}=+1$ ($W_{\mathcal I}$ stands for $\lambda_\kappa$). For $s_{\mathcal I}=-1$ ($W_{\mathcal I}$ stands for $\bar\lambda_\kappa$,
$\langle\kappa\bar\kappa\rangle=-2E_\kappa$, with $\bar\kappa$ for $\bar\lambda_\kappa$ in a bracket) it gives
$\mathcal V=-2E_\kappa^2$. From $k=4$ on, a two-valent vertex can also have two internal edges as its outward arrows
(Sec.~\ref{sm:rule:k4}).

\emph{Vertices with $N\geq3$.} They follow from the frame of \ref{app:linearizing-map}, whose roots are $\alpha^\pm_W=\sigma^\pm_W/\sigma_1$, with $\sigma_1$ the first
component of $\sigma^\pm_W$, so $\nu^\pm_W=E_W/\sigma_1^2$. For a spinor $\sigma$ let $U_\sigma$ be the
frame~\eqref{sm:frame} at $\alpha=\sigma$, with $\ell_\sigma$ the corresponding vector. Equation~\eqref{sm:wf:frame-expansion} is
homogeneous of degree zero in $\ell_\alpha$, so $U_\sigma=U_{(1,u_W)}$ with $u_W=\sigma_2/\sigma_1$.
We work at generic momenta: the points $u_C=\sigma_2/\sigma_1$, $\sigma=\sigma^\pm_C$, of the words $C$ and
both helicities met below are finite and pairwise distinct, so every pole in $u$ is simple and no frame is
evaluated on one of its own poles.

\emph{(a) The Jacobian.} Varying Eq.~\eqref{sm:frame} at fixed momenta gives
$(\ell_\alpha\cdot\nabla+g\ell_\alpha\cdot A)\delta U_\alpha=-g(\ell_\alpha\cdot\delta A)U_\alpha$. Write $\delta U_\alpha=U_\alpha\Xi$. This
becomes $\ell_\alpha\cdot\nabla\Xi=-g\,U_\alpha^{-1}(\ell_\alpha\cdot\delta A)U_\alpha$, and the
inverse~\eqref{sm:wf:inverse-prescription} gives
$\Xi_W=\frac{ig}{\ell_\alpha\cdot P_W}[U_\alpha^{-1}(\ell_\alpha\cdot\delta A)U_\alpha]_W$. In
$(\delta U_\alpha)_W=\sum_{W=CD}(U_\alpha)_C\Xi_D$ only the term $C=\varnothing$ contains the full-word
denominator $h_W=\ell_\alpha\cdot P_W$, by genericity, and the bracket contains frames of proper subwords
only. Multiplying by $h_W$ and taking the limit of Eq.~\eqref{sm:wf:normalized-residue}, with
$\ell_{\alpha^\pm_W}=\nu^\pm_W\epsilon^{\mp}_{P_W}$ and $U_{\alpha^\pm_W}=U_\sigma$, the variation of
$b^\pm_W$ is
\begin{equation}
 \delta b^\pm_W=\mp\frac12\bigl[U_\sigma^{-1}(\epsilon^{\mp}_{P_W}\cdot\delta A)\,U_\sigma\bigr]_W,
 \qquad \sigma=\sigma^\pm_W .
 \label{sm:vtx:jacobian}
\end{equation}

\emph{(b) Two chains.} Insert Eq.~\eqref{sm:vtx:jacobian} into the identity
$\sum_{W,s}\tr(\Pi^\pm_{b,\bar W}\delta b^\pm_W)=\tr(\Pi_A\cdot\delta A)$. For the arrow $W_a$ write
$\epsilon_{W_a}=\epsilon^{-s_{W_a}}_{P_{\bar W_a}}$ and $U_{W_a}=U_{\sigma_{W_a}}$. Cyclicity of the trace gives
$\Pi_A=\bar{\mathcal J}_b\Pi_b=-\sum_{W_a}\frac{s_{W_a}}{2}\,\epsilon_{W_a}\,U_{W_a}\Pi_{b,W_a}U_{W_a}^{-1}$: on a word $ZW_aY$
the coefficient of $\Pi_{b,W_a}$ is $-\frac{s_{W_a}}2\epsilon_{W_a}(U_{W_a})_Z(U_{W_a}^{-1})_Y$. Hence
$\tr(\Pi_A\cdot\Pi_A)=\sum_{W_a,W_b}\frac{s_{W_a}s_{W_b}}4\,\epsilon_{W_a}\cdot\epsilon_{W_b}\,
\tr\bigl[\Pi_{b,W_a}(U_{W_a}^{-1}U_{W_b})\Pi_{b,W_b}(U_{W_b}^{-1}U_{W_a})\bigr]$, and $f=-2\tr(\Pi_A\cdot\Pi_A)$ in
Eq.~\eqref{eq:transformed-action}. On the cyclic word $(W_a\,X_1\,W_b\,X_2)$ the two relative frames
contribute their coefficients on the gaps $X_1$ and $X_2$. With
$\epsilon_{W_a}\cdot\epsilon_{W_b}=-\langle W_aW_b\rangle^2/(2E_{W_a}E_{W_b})$,
\begin{equation}
 M_{W_aW_b}=-\frac{s_{W_a}s_{W_b}\langle W_aW_b\rangle^2}{8E_{W_a}E_{W_b}}\,
 (U_{W_a}^{-1}U_{W_b})_{X_1}\,(U_{W_b}^{-1}U_{W_a})_{X_2}.
 \label{sm:vtx:chains}
\end{equation}
An empty gap contributes $1$. The frames are
functionals of $A$ at the same $z$. The following lemma writes them through $b$.

\emph{(c) Relative frame.} For a word $W$ and generic spinors $\alpha,\beta$, using the unrestricted word partitions of Eq.~\eqref{eq:map},
\begin{equation}
 (U_\beta^{-1}U_\alpha)_W=\sum_{W=B_1\cdots B_m}\ \sum_{s_1,\ldots,s_m}(2ig)^m
 \frac{\langle\beta\alpha\rangle\prod_{q=1}^mb^{s_q}_{B_q}}
 {\langle\beta\tau_1\rangle\langle\tau_1\tau_2\rangle\cdots\langle\tau_m\alpha\rangle},
 \qquad \tau_q=\sigma^{s_q}_{B_q}.
 \label{sm:vtx:relative-frame}
\end{equation}
Both sides have degree zero in $\alpha$ and in $\beta$. Take $\alpha=(1,u)$, $\beta=(1,u_\beta)$.
First, let $W=YC$ with $C$ a nonempty suffix and $\sigma=\sigma^\pm_C$. Then
$\operatorname*{Res}_{u=u_C}(U_\alpha)_{W}=(U_\sigma)_Y\operatorname*{Res}_{u=u_C}(U_\alpha)_C$. By
induction on $|Y|$: in Eq.~\eqref{sm:frame-recursion} for $(U_\alpha)_W$ the pole at $u_C$ enters only
through $(U_\alpha)_{D'C}$, $Y=BD'$, whose residues are $(U_\sigma)_{D'}\operatorname*{Res}(U_\alpha)_C$.
At $u_C$ the recursion may be evaluated with $\ell_\sigma$, and
$\ell_\sigma\cdot P_C=-\frac12\langle\sigma\sigma\rangle\langle\sigma\sigma^{\mp}_C\rangle=0$ gives
$\ell_\sigma\cdot P_W=\ell_\sigma\cdot P_Y$, so the sum is Eq.~\eqref{sm:frame-recursion} for
$(U_\sigma)_Y$. Second, for $W\neq\varnothing$,
$\varphi(u)=(U_\beta^{-1}U_\alpha)_W=\sum_{W=XY}(U_\beta^{-1})_X(U_\alpha)_Y$ is rational in $u$ and bounded
at $u=\infty$, since every factor of Eq.~\eqref{sm:wf:frame-expansion} is a ratio of quadratics in $u$.
Its poles are the simple poles $u_C$, for the nonempty suffixes $C$ of $W$ and both helicities, and
$\varphi(u_\beta)=0$. So $\varphi$ is the sum of its pole parts, shifted to vanish at $u_\beta$. For $W=X'C$, the
first step and Eq.~\eqref{sm:wf:normalized-residue}, whose limit is the $u$-residue times
$h_C'(u_C)=\mp E_C$, with $\nu^\pm_C=E_C/\sigma_1^2$, give
$\operatorname*{Res}_{u_C}\varphi=(U_\beta^{-1}U_\sigma)_{X'}\,2ig\,b^\pm_C/\sigma_1^2$, and
$\frac1{u-u_C}-\frac1{u_\beta-u_C}=\frac{\sigma_1^2\langle\beta\alpha\rangle}{\langle\beta\sigma\rangle\langle\sigma\alpha\rangle}$.
Hence
\[
 (U_\beta^{-1}U_\alpha)_W=\sum_{W=X'C}\ \sum_\pm 2ig\,b^\pm_C\,
 \frac{\langle\beta\alpha\rangle}{\langle\beta\sigma\rangle\langle\sigma\alpha\rangle}\,
 (U_\beta^{-1}U_\sigma)_{X'},\qquad \sigma=\sigma^\pm_C .
\]
Applied to $(U_\beta^{-1}U_\sigma)_{X'}$, the same formula supplies the numerator
$\langle\beta\sigma\rangle$, which cancels. The iteration stops at $X'=\varnothing$, where the relative
frame is $1$. This is Eq.~\eqref{sm:vtx:relative-frame}.

\emph{(d) Normalization.} Apply Eq.~\eqref{sm:vtx:relative-frame} with $(\beta,\alpha)=(\sigma_{W_a},\sigma_{W_b})$
on $X_1$ and $(\sigma_{W_b},\sigma_{W_a})$ on $X_2$. By genericity $\sigma_{W_a},\sigma_{W_b}$ are not poles of the frames on the
gaps. The cyclic list $(W_1,\ldots,W_N)$ of
Eq.~\eqref{sm:vtx:M} is $W_a$, the incoming edges of $X_1$, $W_b$, the incoming edges of $X_2$, each with its helicity.
$N-2$ is the number of incoming edges. The two chains close into $\langle W_1W_2\rangle\cdots\langle W_NW_1\rangle$, with numerators
$\langle W_aW_b\rangle\langle W_bW_a\rangle=-\langle W_aW_b\rangle^2$ and the factor $(2ig)^{N-2}\prod_{W_c\neq W_a,W_b}b_{W_c}$.
Equation~\eqref{sm:vtx:chains} becomes
\begin{equation}
 \begin{aligned}
 M_{W_aW_b}[b]&=\sum\frac{s_{W_a}s_{W_b}(2ig)^{N-2}}{8E_{W_a}E_{W_b}}\,
 \frac{\langle W_aW_b\rangle^4}{\langle W_1W_2\rangle\cdots\langle W_NW_1\rangle}
 \prod_{W_c\neq W_a,W_b}b_{W_c}\\
 &=\sum_{(W_1\cdots W_N)\ni W_a,W_b}\frac{\mathcal V_{W_aW_b}(W_1,\ldots,W_N)}{4s_{W_a}s_{W_b}E_{W_a}E_{W_b}}\prod_{W_c\neq W_a,W_b}b_{W_c},
 \end{aligned}
 \label{sm:vtx:M}
\end{equation}
with $\mathcal V$ of Eq.~\eqref{eq:vertex}, since $s_{W_a}s_{W_b}=1/(s_{W_a}s_{W_b})$. The expansion holds for any connection at fixed $z$, so $M_{W_aW_b}$ depends on
$A$ only through $b$.

\section{Proof of the tree rule for $k\geq2$}
\label{sm:mix:section}
\setcounter{figure}{0}
\renewcommand{\thefigure}{S\arabic{figure}}
\renewcommand{\theHfigure}{supp.\arabic{figure}}

We prove Eq.~\eqref{eq:rule} for $k\geq2$. Sec.~\ref{sm:rule:lowk} shows that for a root on a cut leg Eq.~\eqref{eq:central}
reduces to its integral, and how the boundary conditions of $A_{\rm ch}$ fix the solutions for $b$ and $\Pi_b$,
Eqs.~\eqref{eq:bsolution} and \eqref{eq:pisolution}. Sec.~\ref{sm:rule:k23} expands this integral at $k=2$ and $k=3$. Sec.~\ref{sm:rule:counting}
iterates the expansion for every $k$ into directed trees and normalizes their vertices, internal edges and slices,
which gives Eq.~\eqref{eq:rule}.

\subsection{Root representation on a cut leg and the SD equations for $b$ and $\Pi_b$}
\label{sm:rule:lowk}

\emph{Root representation for a root on a cut leg.} Take all negative legs to be cut legs, $i^-_{\zb}$, $i\in S$, with the waves of
Eqs.~\eqref{eq:Gdifference}--\eqref{eq:discvertex}, and a root $r\in S$. The upper endpoint of Eq.~\eqref{eq:root} is unchanged for this root. The steps leading to
Eq.~\eqref{eq:root} use only linearity in the root's wave and that it solves
$(\partial_z^2-E_r^2)\,\cdot=0$, which $d_{E_r}$ also does. The extra
piece $-\epsilon_r^-e^{E_rz}$ of $\epsilon_r^-d_{E_r}$ is
$-e^{E_rz}\epsilon_r^-\cdot(\partial_z-E_r)A_{W_r}$. At generic momenta it has a constant term only
from the $e^{-E_rz}$ term of $A_{W_r}$, which lies along $\epsilon^{+}_{P_{W_r}}=\epsilon_r^-$ by
Eq.~\eqref{sm:rk:helicity-convolutions}, and $\epsilon_r^-\cdot \epsilon_r^-=0$. This extra piece won't contribute. Equations~\eqref{eq:root} and
\eqref{eq:central} then give three terms: the boundary value
$-E_rb^-_{W_r}[a]$, the $\Pi_b$ integral, and the $z=0$ term
$\frac14\epsilon_r^-d_{E_r}(0)\cdot A'_{W_r}(0)$, which vanishes since $d_{E_r}(0)=0$ (at a
three-point vertex with a cut leg the root is put on the cut leg, so this term is absent also at
$n=3$). For $k=1$ the $\Pi_b$ integral vanishes as well, because $(M\Pi_b)_{W_r}$ needs a second
$\Pi_b$, so
\begin{equation}
 V_n[r^-_{\zb}]=-E_r\,b^-_{W_r}[a^+],\qquad n\geq3,
 \label{sm:rule:onecut}
\end{equation}
which gives the terms of Eq.~\eqref{eq:flip-sum} with one cut leg.

For $k\geq2$ the cut negative legs project out every boundary term. Eq.~\eqref{eq:central} still holds for this root,
as just shown, and $V_n[S_{\zb}]=V^\infty_{(rW_r)}+V^0_{(rW_r)}$ by Eq.~\eqref{eq:root}. The $z=0$ term $V^0_{(rW_r)}$ vanishes
because the cut root's wave vanishes at $z=0$, and the boundary value $b^-_{W_r}[a]$ in Eq.~\eqref{eq:central} vanishes
because $W_r$ contains another cut leg $i$, whose wave $\epsilon_i^-d_{E_i}$ also vanishes at $z=0$. Only the integral
remains,
\begin{equation}
 V_n[S_{\zb}]=-4E_r\,\FP\!\int_0^\infty\!\dd z\,e^{-E_rz}\sum_{W'}M_{\bar W_rW'}[b(z)]\,\Pi_{b,W'}(z).
 \label{eq:rooted-momentum}
\end{equation}
Comparing Eq.~\eqref{eq:rooted-momentum} with Eq.~\eqref{eq:root}, and the Schwinger--Dyson equations of $b$ and $\Pi_b$,
Eqs.~\eqref{eq:bsolution} and \eqref{eq:pisolution}, with that of $A$, Eq.~\eqref{eq:classical-recursions},
Eq.~\eqref{eq:rooted-momentum} is indeed the root representation in the variables $b$ and $\Pi_b$. It builds a tree with
the directed plane-wave propagators $\theta(z_h-z_t)\,e^{-s_{\mathcal I}E_{W_{\mathcal I}}(z_h-z_t)}$ as internal edges and the
vertex matrices $M_{W_aW_b}[b]$ as vertices, which gives Eq.~\eqref{eq:rule} after $z$-integration (Sec.~\ref{sm:rule:counting}).

\emph{Boundary conditions of $b$ and $\Pi_b$.} Each of Eqs.~\eqref{eq:canonical-equations} is first order, so $b$ and
$\Pi_b$ each need one boundary condition. Both come from $A_{\rm ch}=K-4G_{\rm ch}(S'[A_{\rm ch}])$,
Eq.~\eqref{eq:classical-recursions}, one at each end, and each fixes the direction of one kernel. The map $b=b[A]$ carries
the waves $K$ into the boundary values and the interaction $S'[A_{\rm ch}]$ into the vertex matrix $M_{W_aW_b}[b]$.

At $z\to0$: $G_{\rm ch}(P;0,w)=0$, so $A_{\rm ch}(0)=K(0)=a$. The map $b[A]$ of Eq.~\eqref{eq:map} turns this into
$b_W(z)\to b_W[a]$ as $z\to0$, a constant derived from the waves $K$, in closed form Eq.~\eqref{eq:bdata}. The boundary
term $b^{(0)}_W(z)=b_W[a]e^{-s_WE_Wz}$ carries this value, so the kernel of the integral term must vanish at $z=0$. Among
the kernels $[\theta(z-w)-c]\,e^{-s_WE_W(z-w)}$ of $\partial_z+s_WE_W$ this selects $c=0$, $\theta(z-w)\,e^{-s_WE_W(z-w)}$,
and $b$ is integrated up from $z=0$, Eq.~\eqref{eq:bsolution}.

At $z\to\infty$: $(\partial_z-iP\times)G_{\rm ch}(P;z,w)=0$ for $z>w$, so what $G_{\rm ch}$ propagates above a vertex
adds no free solution $e^{\pm E_Wz}$ to $H_W=(\partial_zA-B[A])_W$ at generic momenta, and the products $g(A\times A)_W$
carry sums of shorter energies. For $|\bar W|\geq2$, where $\Pi_{b,\bar W}$ has no part linear in $K$,
this turns through $\Pi_A=\frac14H=\bar{\mathcal J}_b\Pi_b$ into
\[
 \bigl[e^{-s_WE_Wz}\,\Pi_{b,\bar W}(z)\bigr]_{z\to\infty}=0,
\]
with $[\cdots]$ the $z$-independent part as in Eq.~\eqref{eq:root}: the free solution $e^{s_WE_Wz}$ of the second of
Eqs.~\eqref{eq:canonical-equations} has coefficient zero. Among the kernels $[\theta(w-z)-c]\,e^{s_WE_W(z-w)}$ of
$\partial_z-s_WE_W$, the $c$ term is this free solution, so $c=0$: the kernel $\theta(w-z)\,e^{s_WE_W(z-w)}$ vanishes as
$z\to\infty$, and $\Pi_b$ is integrated down from $z=\infty$, Eq.~\eqref{eq:pisolution}. At a one-letter word
$\bar W=(i)$, paired with $b_{W_i}$, the condition does not hold, and we compare the two sides of $\Pi_A=\bar{\mathcal J}_b\Pi_b$
word by word. On a one-letter word only the one-letter term of Eq.~\eqref{eq:map} enters, so the Jacobian is the polarization
factor $\mp\frac12\epsilon^{\mp}_{P_W}$ alone, and $\Pi_{b,(i)}$ is the free wave $\Pi_{A,(i)}=\frac14H_{(i)}$, which is
$-\frac12E_i\epsilon_i^-e^{-E_iz}$ on a negative leg and vanishes on a positive leg. This gives
\begin{equation}
 \begin{gathered}
 \Pi_{b,(i^-)}^{(1)}=-E_ie^{-E_iz},\qquad \Pi_{b,(i^+)}^{(1)}=0,\\
 \Pi^{(1)}_{b,\bar W}=0\ \ (|\bar W|\geq2).
 \end{gathered}
 \label{eq:Pione}
\end{equation}
These seeds are the free term $K_{\Pi_b}$ of Eq.~\eqref{eq:pisolution}, $\Pi^{(1)}_b=K_{\Pi_b}$, written with the
superscript $(1)$ that counts the negative legs of the word.
The arrows of the two kernels, $\theta(z-w)$ for $b$ and $\theta(w-z)$ for $\Pi_b$, thus encode the two boundary
conditions of $A_{\rm ch}$. This provides the construction of Eqs.~\eqref{eq:bsolution} and \eqref{eq:pisolution}.
The root's factor $-E_re^{-E_rz}$ in Eq.~\eqref{eq:rooted-momentum} is the seed $\Pi^{(1)}_{b,r^-_{\zb}}$ of
Eq.~\eqref{eq:Pione}, so
\begin{equation}
 V_n[S_{\zb}]=4\FP\!\int_0^\infty\!\dd z\,\Pi_{b,r^-_{\zb}}^{(1)}\sum_{W'}M_{\bar W_rW'}[b]\Pi_{b,W'}.
 \label{sm:rule:rooted-pi}
\end{equation}

\subsection{Two and three negative legs}
\label{sm:rule:k23}

We expand the integral of Eq.~\eqref{sm:rule:rooted-pi} by inserting Eqs.~\eqref{eq:bsolution} and
\eqref{eq:pisolution}, word inside word. A superscript $(m)$ on $b$ or $\Pi_b$ counts the negative legs of its word, which
shows at each step how many negative legs are still to be inserted.

\emph{End values.} Iterating Eqs.~\eqref{eq:bsolution} and \eqref{eq:pisolution}, word inside word, ends at words with
no second term, the end values, of two kinds. A one-letter $\Pi_b$ is its source $\Pi^{(1)}_{b,(i^-_{\zb})}=-E_ie^{-E_iz}$ on a cut
leg, equal to $\Pi^{(1)}_{b,(i^-)}$ since $i^-_{\zb}$ differs from $i^-$ by a flipped positive wave, whose $\Pi_b$
vanishes. The $b$ of
a merging edge of adjacent positive legs has no second term, since that term holds only $\Pi_b$ of
positive legs, which vanish, and it is its boundary term $b^{(0)}_{W_{\mathcal M}}$ (Sec.~\ref{sm:mix:integral}). A single positive leg
is not a merging edge: it attaches to its $\ominus$ directly, with energy $E_i$ in the slices and no factor, since
Eq.~\eqref{eq:bblock} at $m=1$ gives $b^+=1$ and $b^-=0$.

\emph{$k=2$: one vertex.} At $k=2$, with $S=\{i,j\}$, Eq.~\eqref{sm:rule:rooted-pi} is the single integral
$4\FP\!\int\dd z\,\Pi_{b,i^-_{\zb}}^{(1)}M_{ij}[b^{(0)}]\Pi_{b,j^-_{\zb}}^{(1)}$, with $M_{ij}$ of
Eq.~\eqref{sm:vtx:M}. With $s_i=s_j=-1$, the two $\Pi^{(1)}_b$ of Eq.~\eqref{eq:Pione}, $s_iE_ie^{-E_iz}$, and the
factor $4$ cancel the denominator of $M_{ij}$:
\[
 4\Pi^{(1)}_{b,i^-_{\zb}}M_{ij}[b^{(0)}]\Pi^{(1)}_{b,j^-_{\zb}}=\sum_{G,\{s_{\mathcal M}\}}\mathcal V_{ij}\prod_{\mathcal M}b_{W_{\mathcal M}}^{s_{\mathcal M}}[a^+]\,
 e^{-E_vz},
\]
with $E_v$ of Eq.~\eqref{eq:two-main}. The single $z$-integral gives $1/E_v$, the slice of this tree. For general
$n$ the positive vertices $\oplus$ in the picture stand for the merging edges of the grouping $G$ of the positive legs,
possibly none:
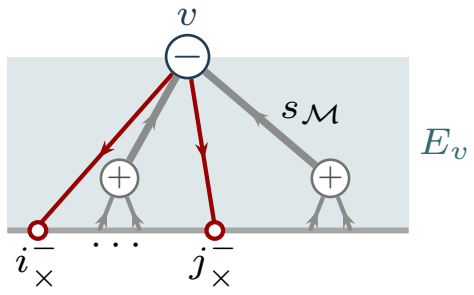
\begin{equation}
 \begin{aligned}
 V_n[i^-_{\zb},j^-_{\zb}]&=\sum_{G,\{s_{\mathcal M}\}}\input{figs_prl/inline_onevertex_generic}
 =\sum_{G,\{s_{\mathcal M}\}}\frac{\mathcal V_{ij}\prod_{\mathcal M}b_{W_{\mathcal M}}^{s_{\mathcal M}}[a^+]}{E_v}.
 \end{aligned}
 \label{eq:two}
\end{equation}

\emph{$k=3$: two vertices, and the root drops out.} At $k=3$ the root vertex $M_{\bar W_rW'}$ has exactly one outward arrow
or incoming edge beyond the end values that carries a negative label. Either its second outward arrow is a word with two
negative labels, $\Pi_b^{(2)}$ (the integral of Eq.~\eqref{eq:pisolution}, from $z$ to $\infty$), or one incoming edge $W$
has one, $b^{(1)}_W$ (the second term of Eq.~\eqref{eq:bsolution}, from $0$ to $z$):
\begin{equation}
 \begin{aligned}
 &V_n[i^-_{1,\zb},i^-_{2,\zb},i^-_{3,\zb}]\\
 &\quad=4\FP\!\int_0^\infty\!\dd z\,\Pi_{b,r^-_{\zb}}^{(1)}\sum_x
 \Bigl[M_{\bar W_rW'}[b^{(0)}]\,\Pi_{b,W'}^{(2)}
 +\sum_W\frac{\partial M_{\bar W_rW'}}{\partial b_W}\Big|_{b^{(0)}}b^{(1)}_W\,\Pi_{b,W'}^{(1)}\Bigr].
 \end{aligned}
 \label{eq:two-nestings-main}
\end{equation}
For words with one and two
negative labels and only end values inside,
\begin{equation}
 \begin{gathered}
 b^{(1)}_W(z)=4\int_0^z\!\dd w\;e^{-s_WE_W(z-w)}
   \sum_{i\in S}M_{\bar W i}[b^{(0)}](w)\,\Pi^{(1)}_{b,i}(w),\\
 \Pi^{(2)}_{b,\bar W}(z)=2\FP\!\int_z^\infty\!\dd u\;e^{s_WE_W(z-u)}
   \sum_{i,j\in S}\Pi^{(1)}_{b,i}(u)\,
   \frac{\partial M_{ij}}{\partial b_W}\Big|_{b^{(0)}}(u)\,
   \Pi^{(1)}_{b,j}(u).
 \end{gathered}
 \label{sm:rule:b1}
\end{equation}
Either term adds one internal edge, whose factor $\theta(z_h-z_t)e^{-s_{\mathcal I}E_{W_{\mathcal I}}(z_h-z_t)}$, with the $1/(s_{\mathcal I}E_{W_{\mathcal I}})$ of
the outward arrow at its tail (Sec.~\ref{sm:rule:section}), is the propagator of Eq.~\eqref{sm:rule:normalized}. The two terms of Eq.~\eqref{eq:two-nestings-main},
$M_{\bar W_rW'}[b^{(0)}]\Pi^{(2)}_{b,W'}$ and $(\partial M_{\bar W_rW'}/\partial b_W)\,b^{(1)}_W\Pi^{(1)}_{b,W'}$, are the two
pictures on the left of Eq.~\eqref{eq:root-drop}. With $\kappa$ the negative leg at $\ominus_t$, the root drawn as a thick stub and positive legs omitted,
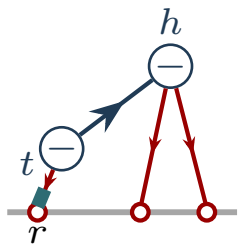
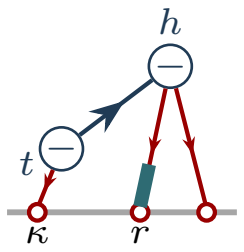
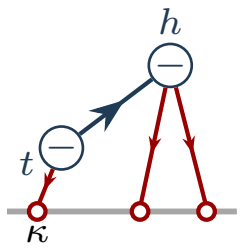
\begin{equation}
 \input{figs_prl/inline_k3_roottail}
 +\sum_{\kappa\neq r}\input{figs_prl/inline_k3_roothead}
 =\sum_\kappa\,\input{figs_prl/inline_k3_tree}.
 \label{eq:root-drop}
\end{equation}
In the first term $\Pi_b^{(2)}$ fills the root's second outward arrow, so the root vertex is $\ominus_t$. In the
second $b^{(1)}_W$ fills an incoming edge, so the root vertex is $\ominus_h$. A tree whose $\ominus_t$ leg is the root
appears in the first term, any other tree in the second, so each tree appears once and the root drops
out (Sec.~\ref{sm:rule:counting}).
$\kappa$ is the only negative leg in $W_{\mathcal I}$. Positive legs may sit at either vertex. Summing over $\kappa$, the consecutive words $W_{\mathcal I}$ containing it, the
internal-edge helicity $s_{\mathcal I}$ and the groupings $G_t$ and $G_h$ at $\ominus_t$ and $\ominus_h$, with their helicities
$\{s_{\mathcal M}\}$ gives, with the slices of
Eq.~\eqref{eq:tree-integral},
\begin{equation}
 \begin{aligned}
 &V_n[i^-_{1,\zb},i^-_{2,\zb},i^-_{3,\zb}]
 =\sum_{G_t,G_h,\{s_{\mathcal M}\}}\sum_\kappa\Bigl(\,
 \input{figs_prl/inline_twovertex_single}
 +\sum_{W_{\mathcal I}\supsetneq(\kappa)}\sum_{s_{\mathcal I}}\,
 \input{figs_prl/inline_twovertex_generic}\Bigr)\\[-2pt]
 &\quad=\sum_{\kappa,W_{\mathcal I},s_{\mathcal I}}\sum_{G_t,G_h,\{s_{\mathcal M}\}}\frac{\mathcal V_{\ominus_t}\,\mathcal V_{\ominus_h}\prod_{\mathcal M}b_{W_{\mathcal M}}^{s_{\mathcal M}}[a^+]}
 {s_{\mathcal I}E_{W_{\mathcal I}}\,(E_t+E_h)\,(E_h+s_{\mathcal I}E_{W_{\mathcal I}})},
 \end{aligned}
 \label{eq:three}
\end{equation}
with $E_t$, $E_h$ as in Eq.~\eqref{eq:three-main}. Equation~\eqref{eq:three-main} is its case $S=\{1,2,3\}$.

The factor of $\ominus_t$, $\mathcal V_{\ominus_t}=\mathcal V_{\kappa W_{\mathcal I}}$, is labelled by its two
outward arrows, the leg $\kappa$ and the tail of the internal edge $\mathcal I$.
For $W_{\mathcal I}=(\kappa)$, $\ominus_t$ is the two-valent vertex of Eq.~\eqref{sm:mix:bivalent}, nonzero only at $s_{\mathcal I}=-1$, where it
sits at its own $z$ below $\ominus_h$ with energy $E_\kappa$. Its factor in $M_{W_aW_b}$ is $-\frac12$, and Eq.~\eqref{sm:rule:b1} gives
$b^{(1)}_{(\kappa)}(z)=4(-\frac12)\int_0^z\dd w\,e^{E_\kappa(z-w)}(-E_\kappa e^{-E_\kappa w})
=-d_{E_\kappa}(z)$, the $b$ of $\kappa$'s own cut-leg wave. The vertex $\ominus_h$, of energy $E_h$,
integrates $e^{-E_hz}(e^{E_\kappa z}-e^{-E_\kappa z})$ to $2E_\kappa/[(E_h+E_\kappa)(E_h-E_\kappa)]$:
the two slices $E_t+E_h$ and $E_h+s_{\mathcal I}E_{W_{\mathcal I}}$, with $E_t=E_\kappa$ and $s_{\mathcal I}E_{W_{\mathcal I}}=-E_\kappa$, and the factor
$2E_\kappa=\mathcal V_{\kappa(\kappa)}/(s_{\mathcal I}E_{W_{\mathcal I}})$ of $\ominus_t$ with its internal edge. So $\ominus_h$ sees $\bar\lambda_\kappa$ at
energy $-E_\kappa$, as for a flipped leg in Eq.~\eqref{eq:flip-sum}.

\subsection{General $k$}
\label{sm:rule:counting}

\emph{Insertions.} In pictures, with the end at $z$ a square, the insertions are


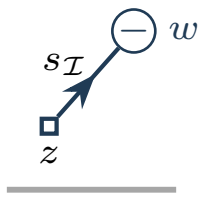
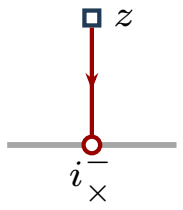
\begin{equation}
 \begin{aligned}
 b_W(z)&=\input{figs_prl/inline_insert_b}+\input{figs_prl/inline_insert_bzero},\\
 \Pi_{b,\bar W}(z),\ |\bar W|\geq2,&=\input{figs_prl/inline_insert_pi},\qquad
 \Pi_{b,(i^-)}(z)=\input{figs_prl/inline_insert_pione}.
 \end{aligned}
 \label{eq:insertions}
\end{equation}
In Eq.~\eqref{eq:insertions} each picture includes its coefficient, $4$ or $2$, and its sums over arrows and edges. The
second picture of $b_W$ is the boundary term $e^{-s_WE_Wz}b_W[a]$, a merging edge, nonzero only when $W$ consists of
consecutive positive legs. The last picture is the one-letter $\Pi_{b,(i^-)}=-E_ie^{-E_iz}$ of a cut leg. These two are the end values $b^{(0)}$ and $\Pi_b^{(1)}$. In the other
two pictures the edge drawn is an internal edge $\mathcal I$ with $W_{\mathcal I}=W$ and $s_{\mathcal I}=s_W$. In the first of them the circle is the vertex $M_{\bar WW'}[b]\Pi_{b,W'}$
at $w<z$, which the internal edge leaves through its outward arrow $\bar W$, and the end $b_W$ at $z$ (open square) is
its head. In the second the end $\Pi_{b,\bar W}$ at $z$ is its tail, and the vertex
$\Pi_{b,W'}\,\partial M_{W'W''}/\partial b_W\,\Pi_{b,W''}$ at $w>z$ receives the internal edge as its incoming edge $W$. The
vertex's own arrows and edges $b,\Pi_b$ are again of the form~\eqref{eq:insertions}.
Iterating Eq.~\eqref{eq:insertions}, word inside word, ordered by the number $m$ of cut legs in the word, with positive
legs omitted as in Eq.~\eqref{eq:two-nestings-main} and sums over legs implied, the first trees are
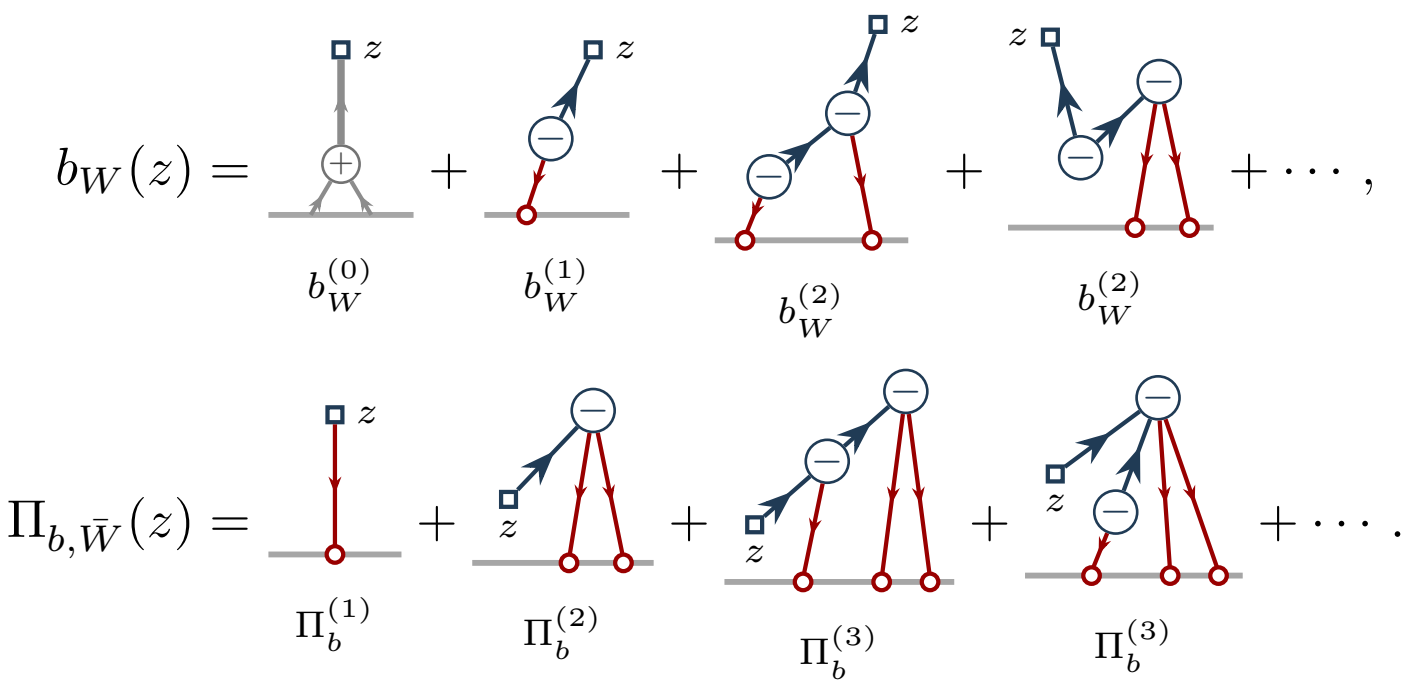
\begin{equation}
 \begin{aligned}
 b_W(z)&=\input{figs_prl/ser_b0}+\input{figs_prl/ser_b1}+\input{figs_prl/ser_b2a}+\input{figs_prl/ser_b2b}+\cdots,\\[2pt]
 \Pi_{b,\bar W}(z)&=\input{figs_prl/ser_p1}+\input{figs_prl/ser_p2}+\input{figs_prl/ser_p3a}+\input{figs_prl/ser_p3b}+\cdots.
 \end{aligned}
 \label{sm:rule:series}
\end{equation}
A tree of $b^{(m)}_W$ has $m$ vertices, and a tree of $\Pi^{(m)}_b$ has $m-1$, since only in $b$ is the square the head of
an internal edge whose tail is a vertex. The terms $m\leq1$ of $b$ and $m\leq2$ of $\Pi_b$ are Eq.~\eqref{eq:two-nestings-main}.

\emph{Directed trees.} For every $k\geq2$, expand $M_{W_aW_b}[b]$ around $b^{(0)}$ in Eq.~\eqref{sm:rule:rooted-pi},
\begin{equation}
 V_n[S_{\zb}]=4\FP\!\int_0^\infty\!\dd z\;
 \Pi_{b,r}^{(1)}\cdot\sum_{d\geq0}\frac1{d!}\,
 \frac{\partial^dM}{\partial b^d}\Big|_{b^{(0)}}
 \bigl[b-b^{(0)},\ldots,b-b^{(0)}\bigr]\,\Pi_b,
 \label{sm:rule:taylor}
\end{equation}
and insert Eq.~\eqref{eq:insertions} for each $b-b^{(0)}$ and each $\Pi_b$ until only $b^{(0)}$ and $\Pi_b^{(1)}$ remain.
Since a boundary product with a cut leg vanishes, $b-b^{(0)}$ is the integral term of Eq.~\eqref{eq:bsolution} alone.
Each step adds one factor $M_{W_aW_b}$ and one internal edge $\theta(z_h-z_t)e^{-s_{\mathcal I}E_{W_{\mathcal I}}(z_h-z_t)}$, and
every $M_{W_aW_b}$ carries the coefficient $4$: at the root from Eq.~\eqref{sm:rule:rooted-pi}, at a tail from
Eq.~\eqref{eq:bsolution}, and at a head from the $2$ of Eq.~\eqref{eq:pisolution} times the two orders of its pair of
$\Pi_b$. So the two $\Pi_b$ of each $M_{W_aW_b}$ are its two outward arrows, to cut legs or to tails of internal edges leaving
upward, and every other $b$ is $b^{(0)}$ or an internal edge arriving from below: each $\ominus$ of Sec.~\ref{sec:general}
has exactly two outward arrows. Each term therefore forms a directed tree: its vertices are the factors $M_{W_aW_b}$, its
edges the internal edges, each directed from tail to head, its root the vertex holding $\Pi^{(1)}_{b,r}$, and its leaves
the cut legs and the merging edges $b^{(0)}$. The $1/d!$ cancels the $d!$ orders of the $d$ incoming edges. Every directed tree appears
once: built from the root one vertex at a time, a vertex joined through an edge entering the built part is its tail,
reached through $b-b^{(0)}$, and one joined through an edge leaving it is its head, reached through $\Pi_b$.

\emph{Vertex count.} Each vertex has two outward arrows. Each cut leg gives one, and each internal edge gives one
at its tail. A tree has one internal edge fewer than vertices, so it has $k-1$ vertices and $k-2$ internal edges.

\label{sm:rule:section}
\label{sm:rule:slices}

\emph{Vertices and internal edges.} A term is a tree of factors $M_{W_aW_b}$ at positions $z_v$ joined by internal edges.
Each factor $M_{W_aW_b}$
carries the coefficient $4$ (Sec.~\ref{sm:rule:counting}), which cancels the $\frac14$ of
Eq.~\eqref{sm:vtx:M}:
\begin{equation}
 \begin{aligned}
 V_n[S_{\zb}]={}&\sum_{\rm trees}
 \FP\!\int\prod_v\dd z_v\;
 \prod_v\Biggl[\frac{\mathcal V_v}{s_{x_v}s_{y_v}E_{x_v}E_{y_v}}
 \prod_{\substack{\mathcal M\text{ at }v}}b_{W_{\mathcal M}}^{(0),s_{\mathcal M}}(z_v)
 \prod_{\substack{i\in S\\ \text{at }v}}\Pi^{(1)}_{b,i}(z_v)\Biggr]\\
 &\times\prod_{\mathcal I}\theta\bigl(z_h-z_t\bigr)\,e^{-s_{\mathcal I}E_{W_{\mathcal I}}(z_h-z_t)},
 \end{aligned}
 \label{sm:rule:pv}
\end{equation}
where $x_v,y_v$ are the two outward arrows of the vertex $v$, $t$ and $h$ label the tail $\ominus_t$ and the
head $\ominus_h$ of the internal edge $\mathcal I$, and the sum includes the groupings $G$ with their helicities
$\{s_{\mathcal M}\}$ and both helicities $s_{\mathcal I}$
on each internal edge. The edges at $v$ that are not internal edges are the merging edges, with $b^{(0)}$ of
Sec.~\ref{sm:mix:integral}, the single positive legs, and the cut legs of $S$, with $\Pi^{(1)}_b$ of Eq.~\eqref{eq:Pione}. The head of
an internal edge carries no $b^{(0)}$.

\emph{Normalization.} The $\Pi^{(1)}_b$ of a cut leg cancels the factor
$s_iE_i$ of its outward arrow: a vertex whose two
outward arrows are negative legs gives exactly $\mathcal V_v$. At the tail of an internal edge $\mathcal I$
one outward arrow holds $\Pi_b^{(m)}$ of Eq.~\eqref{eq:pisolution} (root on the lower side) or is the arrow
$\bar W$ of $M_{\bar WW'}$ in $b^{(m)}$ of Eq.~\eqref{eq:bsolution}, which holds no $\Pi_b$ (root on
the upper side). Neither carries $s_{\mathcal I}E_{W_{\mathcal I}}$, so the factor $1/(s_{\mathcal I}E_{W_{\mathcal I}})$ of that arrow stays and is
assigned to the internal edge, which gives its propagator. Hence
\begin{equation}
 v\to\mathcal V_v
 \prod_{\mathcal M\text{ at }v}b_{W_{\mathcal M}}^{s_{\mathcal M}}[a^+]\;e^{-E_vz_v},
 \qquad
 \mathcal I\to\frac{\theta(z_h-z_t)\,e^{-s_{\mathcal I}E_{W_{\mathcal I}}(z_h-z_t)}}{s_{\mathcal I}E_{W_{\mathcal I}}},
 \label{sm:rule:normalized}
\end{equation}
with $E_v$ the sum of $E_i$ over the legs at $v$ and of $s_{\mathcal M}E_{W_{\mathcal M}}$ over its merging edges, as in Eq.~\eqref{eq:two-main}.

\emph{Slices.} What remains under the integral is
$\prod_ve^{-E_vz_v}\prod_{\mathcal I}\theta(z_h-z_t)e^{-s_{\mathcal I}E_{W_{\mathcal I}}(z_h-z_t)}$. The $\theta(z_h-z_t)$ of the
arrows allow exactly the $z$-orderings of the vertices. Take a $z$-ordering, $0<z_1<\cdots<z_{k-1}$, $z_0=0$. Each $z_v$ and each
$z_h-z_t$ is a sum of slice widths $z_j-z_{j-1}$, those below $v$ and those between $t$ and $h$,
so the integrand is $\exp[-\sum_j(z_j-z_{j-1})E^{(j)}_{\rm slice}]$, with $E^{(j)}_{\rm slice}$ the slice energy of Sec.~\ref{sec:general} for the slice
between $z_{j-1}$ and $z_j$, the sum of the energies of the edges it cuts: $E_i$ for a leg $i$,
$s_{\mathcal M}E_{W_{\mathcal M}}$ for a merging edge and $s_{\mathcal I}E_{W_{\mathcal I}}$ for an internal edge. The legs and
merging edges it cuts are those of the vertices above it, so
\begin{equation}
 E^{(j)}_{\rm slice}=\sum_{v:\,z_v\geq z_j}E_v+\sum_{\mathcal I:\,z_t<z_j\leq z_h}s_{\mathcal I}E_{W_{\mathcal I}}.
 \label{sm:rule:Eslice}
\end{equation}
Summing over the $z$-orderings, and drawing each slice as a shaded band between $z=0$ and the first vertex or between
consecutive vertices,
\begin{equation}
 \begin{aligned}
 &\FP\!\int\prod_v\dd z_v\,e^{-E_vz_v}\prod_{\mathcal I}\theta(z_h-z_t)\,e^{-s_{\mathcal I}E_{W_{\mathcal I}}(z_h-z_t)}
 =\sum_{\text{$z$-orderings}}\FP\!\int_{0<z_1<\cdots<z_{k-1}}\prod_j\dd z_j\,e^{-(z_j-z_{j-1})E^{(j)}_{\rm slice}}\\
 &=\sum_{\text{$z$-orderings}}\!\input{figs_prl/inline_slices_generic}.
 \end{aligned}
 \label{eq:tree-integral}
\end{equation}
Each ordered integral gives the product $\prod_j1/E^{(j)}_{\rm slice}$ of the tree, where a factor with
$E^{(j)}_{\rm slice}<0$ is the finite part of Eq.~\eqref{sm:rk:fp}. With Eq.~\eqref{sm:rule:normalized} this gives Eq.~\eqref{eq:rule}.

\section{Explicit examples}
\label{sm:checks:section}

The arguments of $\mathcal V$ are the words of the edges at the vertex, in cyclic order, as in Eq.~\eqref{eq:vertex}: a leg
$i$ is written $i$, a composite word carries its helicity as in the bracket of words of Sec.~\ref{sec:general}, and a bar, as in $\bar i$,
replaces $\lambda_i$ by $\bar\lambda_i$.

\subsection{Four points}
\label{sm:rule:n4}

\emph{Two negative legs.} For $(1^-2^-3^+4^+)$ the groupings are $(3)(4)$ and $(34)$, the second with the merging edge
$(3^+4^+)$ at both helicities. Eq.~\eqref{eq:two} gives three terms,
\begin{equation}
 \begin{aligned}
 V_4[1^-_{\zb},2^-_{\zb}]&=\input{figs_prl/inline_n4_k2_single}\;+\;\sum_{\pm}\input{figs_prl/inline_n4_k2_block}\\
 &=\frac{\mathcal V_{12}(1,2,3,4)}{E_1+E_2+E_3+E_4}
 +\sum_{\pm}\frac{\mathcal V_{12}(1,2,(34))\,b_{34}^\pm[a^+]}
 {E_1+E_2\pm E_{34}},
 \end{aligned}
 \label{eq:mhv-four-term}
\end{equation}
with the word $(34)$ carrying the helicity $\pm$ in the brackets, whose first term has the MHV Parke--Taylor form at its total-energy
pole. For $(1^-2^+3^-4^+)$ the positive legs are isolated, so there is no merging edge and Eq.~\eqref{eq:two} has one term,
\begin{equation}
 V_4[1^-_{\zb},3^-_{\zb}]=\input{figs_prl/inline_n4_k2_alt}
 =\frac{\mathcal V_{13}(1,2,3,4)}{E_1+E_2+E_3+E_4}.
 \label{eq:mhv-four-alt}
\end{equation}

\subsection{Five points}
\label{sm:rule:n5}

\emph{Two negative legs.} For $(1^-2^-3^+4^+5^+)$, Eq.~\eqref{eq:two-main} has seven terms,
\begin{equation}
 \begin{aligned}
 V_5[1^-_{\zb},2^-_{\zb}]={}&\input{figs_prl/inline_n5_k2_single}+\sum_{\pm}\input{figs_prl/inline_n5_k2_b34}\\
 &+\sum_{\pm}\input{figs_prl/inline_n5_k2_b45}+\sum_{\pm}\input{figs_prl/inline_n5_k2_b345}\\
 ={}&\frac{\mathcal V_{12}(1,2,3,4,5)}{E_1+\cdots+E_5}
 +\sum_{\pm}\frac{\mathcal V_{12}(1,2,(34),5)\,b^\pm_{34}[a^+]}
 {E_1+E_2+E_5\pm E_{34}}\\
 &+\sum_{\pm}\frac{\mathcal V_{12}(1,2,3,(45))\,b^\pm_{45}[a^+]}
 {E_1+E_2+E_3\pm E_{45}}
 +\sum_{\pm}\frac{\mathcal V_{12}(1,2,(345))\,b^\pm_{345}[a^+]}
 {E_1+E_2\pm E_{345}}.
 \end{aligned}
 \label{sm:rule:n5-two}
\end{equation}
with the word of the merging edge carrying the helicity $\pm$ in the brackets of each term.

\emph{Three negative legs, $(1^-2^-3^+4^-5^+)$.} The positive legs are isolated, so there is no
merging edge and each tree has one grouping. Eq.~\eqref{eq:three} has the eight words $W_{\mathcal I}$: $(1)$, $(2)$, $(4)$,
$(23)$, $(34)$, $(45)$, $(51)$ and $(345)$. With the word $W_{\mathcal I}$ carrying $s_{\mathcal I}$ in the brackets, the lower slice $E_T=E_1+\cdots+E_5$ and the
number of terms in parentheses,
{\small
\begin{align}
 \mathcal T_1\ (1):\ &\input{figs_prl/inline_n5_k3_T1}=\frac{2E_1\,\mathcal V_{24}(\bar1,2,3,4,5)}{(E_2+E_3+E_4+E_5-E_1)\,E_T},\notag\\
 \mathcal T_2\ (1):\ &\input{figs_prl/inline_n5_k3_T2}=\frac{2E_2\,\mathcal V_{41}(1,\bar2,3,4,5)}{(E_1+E_3+E_4+E_5-E_2)\,E_T},\notag\\
 \mathcal T_4\ (1):\ &\input{figs_prl/inline_n5_k3_T4}=\frac{2E_4\,\mathcal V_{12}(1,2,3,\bar4,5)}{(E_1+E_2+E_3+E_5-E_4)\,E_T},\notag\\
 \mathcal T_{23}\ (2):\ &\sum_{s_{\mathcal I}=\pm1}\input{figs_prl/inline_n5_k3_T23}=\sum_{s_{\mathcal I}=\pm1}\frac{\mathcal V_{2W_{\mathcal I}}(W_{\mathcal I},2,3)\,\mathcal V_{41}(4,5,1,W_{\mathcal I})}{s_{\mathcal I}E_{23}\,E_T\,(E_1+E_4+E_5+s_{\mathcal I}E_{23})},\notag\\
 \mathcal T_{34}\ (2):\ &\sum_{s_{\mathcal I}=\pm1}\input{figs_prl/inline_n5_k3_T34}=\sum_{s_{\mathcal I}=\pm1}\frac{\mathcal V_{4W_{\mathcal I}}(W_{\mathcal I},3,4)\,\mathcal V_{12}(5,1,2,W_{\mathcal I})}{s_{\mathcal I}E_{34}\,E_T\,(E_1+E_2+E_5+s_{\mathcal I}E_{34})},
 \label{sm:rule:n5-three}\\
 \mathcal T_{45}\ (2):\ &\sum_{s_{\mathcal I}=\pm1}\input{figs_prl/inline_n5_k3_T45}=\sum_{s_{\mathcal I}=\pm1}\frac{\mathcal V_{4W_{\mathcal I}}(W_{\mathcal I},4,5)\,\mathcal V_{12}(1,2,3,W_{\mathcal I})}{s_{\mathcal I}E_{45}\,E_T\,(E_1+E_2+E_3+s_{\mathcal I}E_{45})},\notag\\
 \mathcal T_{51}\ (2):\ &\sum_{s_{\mathcal I}=\pm1}\input{figs_prl/inline_n5_k3_T51}=\sum_{s_{\mathcal I}=\pm1}\frac{\mathcal V_{1W_{\mathcal I}}(W_{\mathcal I},5,1)\,\mathcal V_{24}(2,3,4,W_{\mathcal I})}{s_{\mathcal I}E_{51}\,E_T\,(E_2+E_3+E_4+s_{\mathcal I}E_{51})},\notag\\
 \mathcal T_{345}\ (2):\ &\sum_{s_{\mathcal I}=\pm1}\input{figs_prl/inline_n5_k3_T345}=\sum_{s_{\mathcal I}=\pm1}\frac{\mathcal V_{4W_{\mathcal I}}(W_{\mathcal I},3,4,5)\,\mathcal V_{12}(1,2,W_{\mathcal I})}{s_{\mathcal I}E_{345}\,E_T\,(E_1+E_2+s_{\mathcal I}E_{345})}.\notag
\end{align}
}%
and $V_5[1^-_{\zb},2^-_{\zb},4^-_{\zb}]$ is the sum of these thirteen terms.

\subsection{Six points}
\label{sm:rule:n6}

\emph{Adjacent negative legs.} For $(1^-2^-3^-4^+5^+6^+)$ of Eq.~\eqref{eq:k3-n5-sum}, the sums over the groupings $G_t$ and
$G_h$ at $\ominus_t$ and $\ominus_h$ are
\begin{equation}
 \begin{aligned}
 &\mathcal T_{W_{\mathcal I}}=\mathcal T^{|(4)(5)(6)}_{W_{\mathcal I}}+\mathcal T^{|(45)(6)}_{W_{\mathcal I}}+\mathcal T^{|(4)(56)}_{W_{\mathcal I}}+\mathcal T^{|(456)}_{W_{\mathcal I}}\quad(W_{\mathcal I}=2,3),\qquad
 \mathcal T_{34}=\mathcal T^{(4)|(5)(6)}_{34}+\mathcal T^{(4)|(56)}_{34},\\
 &\mathcal T_{345}=\mathcal T^{(4)(5)|(6)}_{345}+\mathcal T^{(45)|(6)}_{345},\qquad
 \mathcal T_{3456}=\mathcal T^{(4)(5)(6)|}_{3456}+\mathcal T^{(45)(6)|}_{3456}+\mathcal T^{(4)(56)|}_{3456}+\mathcal T^{(456)|}_{3456}.
 \end{aligned}
 \label{sm:rule:n6-groupings}
\end{equation}
Let $E_G=\sum_{\mathcal M}s_{\mathcal M}E_{W_{\mathcal M}}$ be the signed energy of the merging edges of a grouping $G$, and $G$ inside a vertex stand for
these edges in their cyclic order. With the word $W_{\mathcal I}$ carrying $s_{\mathcal I}$ in the brackets, and the number of terms in parentheses,
{\small
\begin{align}
 \mathcal T_2\ (7):\ &2E_2\sum_{G_h,\{s_{\mathcal M}\}}\frac{\mathcal V_{31}(\bar2,3,G_h,1)\prod_{\mathcal M}b^{s_{\mathcal M}}_{W_{\mathcal M}}[a^+]}{(E_1+E_3-E_2+E_{G_h})(E_1+E_2+E_3+E_{G_h})},\notag\\
 \mathcal T_3\ (7):\ &2E_3\sum_{G_h,\{s_{\mathcal M}\}}\frac{\mathcal V_{12}(\bar3,G_h,1,2)\prod_{\mathcal M}b^{s_{\mathcal M}}_{W_{\mathcal M}}[a^+]}{(E_1+E_2-E_3+E_{G_h})(E_1+E_2+E_3+E_{G_h})},\notag\\
 \mathcal T_{34}\ (6):\ &\sum_{s_{\mathcal I}=\pm1}\sum_{G_h,\{s_{\mathcal M}\}}\frac{\mathcal V_{3W_{\mathcal I}}(W_{\mathcal I},3,4)\,\mathcal V_{12}(W_{\mathcal I},G_h,1,2)\prod_{\mathcal M}b^{s_{\mathcal M}}_{W_{\mathcal M}}[a^+]}
 {s_{\mathcal I}E_{34}\,(E_1+E_2+E_3+E_4+E_{G_h})\,(E_1+E_2+E_{G_h}+s_{\mathcal I}E_{34})},
 \label{sm:rule:n6-adj}\\
 \mathcal T_{345}\ (6):\ &\sum_{s_{\mathcal I}=\pm1}\sum_{G_t,\{s_{\mathcal M}\}}\frac{\mathcal V_{3W_{\mathcal I}}(W_{\mathcal I},3,G_t)\prod_{\mathcal M}b^{s_{\mathcal M}}_{W_{\mathcal M}}[a^+]\;\mathcal V_{12}(W_{\mathcal I},6,1,2)}
 {s_{\mathcal I}E_{345}\,(E_1+E_2+E_3+E_6+E_{G_t})\,(E_1+E_2+E_6+s_{\mathcal I}E_{345})},\notag\\
 \mathcal T_{3456}\ (14):\ &\sum_{s_{\mathcal I}=\pm1}\sum_{G_t,\{s_{\mathcal M}\}}\frac{\mathcal V_{3W_{\mathcal I}}(W_{\mathcal I},3,G_t)\prod_{\mathcal M}b^{s_{\mathcal M}}_{W_{\mathcal M}}[a^+]\;\mathcal V_{12}(W_{\mathcal I},1,2)}
 {s_{\mathcal I}E_{3456}\,(E_1+E_2+E_3+E_{G_t})\,(E_1+E_2+s_{\mathcal I}E_{3456})},\notag
\end{align}
}%
with $G_h$ running over the groupings of $4^+5^+6^+$ in $\mathcal T_2$ and $\mathcal T_3$ and of $5^+6^+$ in $\mathcal T_{34}$, and $G_t$
over those of $4^+5^+6^+$ in $\mathcal T_{3456}$ and of $4^+5^+$ in $\mathcal T_{345}$. Mirroring the last four rows under $P$ of Eq.~\eqref{eq:k3-n5-sum} gives the other $33$ terms, $73$ in all. One
tree of each row, at the grouping into single positive legs, is
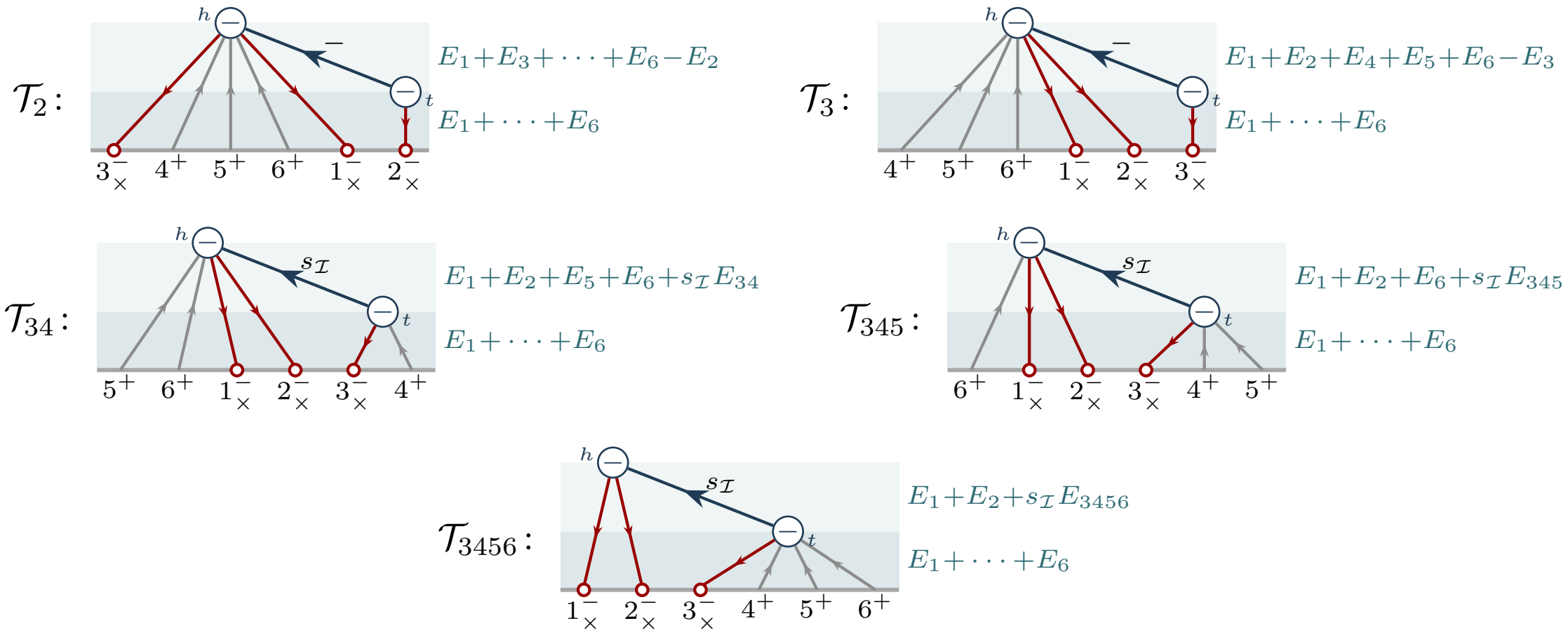
\begin{equation}
 \begin{gathered}
 \mathcal T_2\colon\ \input{figs_prl/inline_n6_k3_A2}\qquad
 \mathcal T_3\colon\ \input{figs_prl/inline_n6_k3_A3}\\[4pt]
 \mathcal T_{34}\colon\ \input{figs_prl/inline_n6_k3_A34}\qquad
 \mathcal T_{345}\colon\ \input{figs_prl/inline_n6_k3_A345}\\[4pt]
 \mathcal T_{3456}\colon\ \input{figs_prl/inline_n6_k3_A3456}
 \end{gathered}
 \label{sm:rule:n6-adj-pics}
\end{equation}

\emph{Alternating negative legs.} For $(1^-2^+3^-4^+5^-6^+)$ the vertex $\ominus_t$ holds one negative leg with none, one or both of its
positive neighbours, and there is no merging edge. With $R$ the cyclic shift of all labels by
one, the complete contact is
\begin{equation}
 V_6[1^-_{\zb},3^-_{\zb},5^-_{\zb}]=(1+R^2+R^4)\bigl(\mathcal T_{1}+\mathcal T_{61}+\mathcal T_{12}+\mathcal T_{612}\bigr),
 \label{sm:rule:n6-sum}
\end{equation}
with $\mathcal T_{W_{\mathcal I}}$ given by Eq.~\eqref{eq:three} at fixed word $W_{\mathcal I}$. This counts twelve graphs, a graph being a tree with its $z$-ordering and its assignments of $\mathcal I$ and $\mathcal M$ left free. One tree of $\mathcal T_1$, $\mathcal T_{61}$ and $\mathcal T_{12}$ each is
\begin{equation}
 \begin{gathered}
 \mathcal T_1\colon\ \input{figs_prl/inline_n6_k3_B1}\qquad
 \mathcal T_{61}\colon\ \input{figs_prl/inline_n6_k3_B61}\\[4pt]
 \mathcal T_{12}\colon\ \input{figs_prl/inline_n6_k3_B12}
 \end{gathered}
 \label{sm:rule:n6-alt-pics}
\end{equation}
and $\mathcal T_{612}$ is written out below. With the word $(612)$ carrying $s_{\mathcal I}$ on the internal
edge,
\begin{equation}
 \begin{aligned}
 &\mathcal T_{612}=\sum_{s_{\mathcal I}=\pm1}\input{figs_prl/inline_n6_tree612}\\
 &=\sum_{s_{\mathcal I}=\pm1}\underbrace{\frac{1}{s_{\mathcal I}E_{612}}}_{\text{internal edge}}\underbrace{\frac{1}{E_T}}_{\text{slice}}\underbrace{\frac{1}{E_h+s_{\mathcal I}E_{612}}}_{\text{slice}}\underbrace{\frac{(2ig)^2}{2}\,\frac{\langle1\,(612)\rangle^4}{\langle61\rangle\langle12\rangle\langle2\,(612)\rangle\langle(612)\,6\rangle}}_{\ominus_t\colon\ \mathcal V_{1W_{\mathcal I}}}\\
 &\quad\times\underbrace{\frac{(2ig)^2}{2}\,\frac{\langle35\rangle^4}{\langle(612)\,3\rangle\langle34\rangle\langle45\rangle\langle5\,(612)\rangle}}_{\ominus_h\colon\ \mathcal V_{35}},
 \end{aligned}
 \label{eq:rule-n6}
\end{equation}
with $E_T=E_1+\cdots+E_6$ and $E_h=E_3+E_4+E_5$.

\subsection{Eight points}
\label{sm:rule:k4}

\begin{figure}[htbp]
\centering
\input{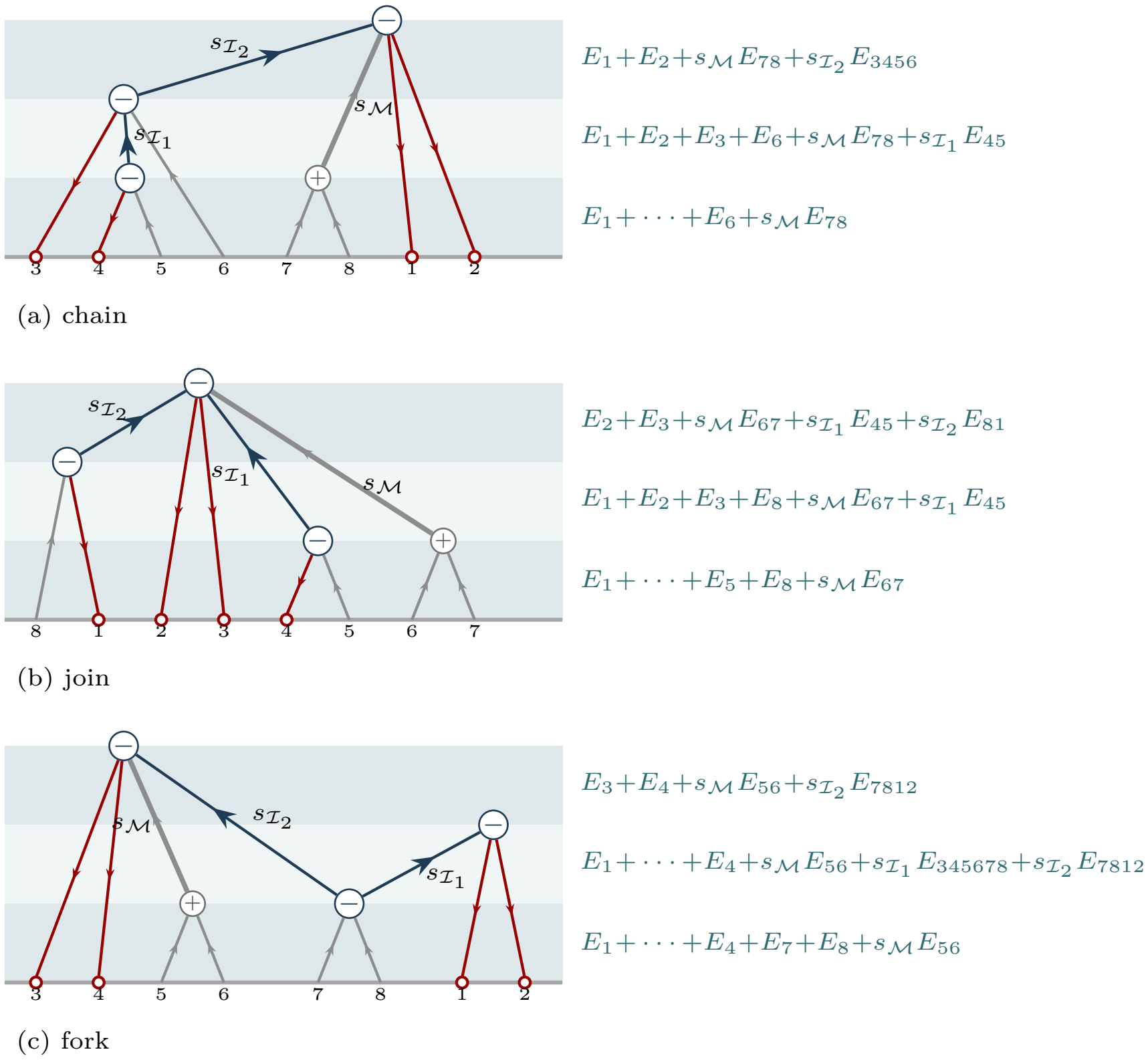}
\caption{One tree of each pattern for $(1^-2^-3^-4^-5^+6^+7^+8^+)$, drawn as in Eq.~\eqref{eq:rule-graph}, with the
lowest $z$-ordering and the slice energies on the right.}
\label{sm:fig:k4n8}
\end{figure}

Here we list some of the terms in the $104$ graphs of $(1^-2^-3^-4^-5^+6^+7^+8^+)$. For $k=4$ a graph has two internal
edges $\mathcal I_1,\mathcal I_2$ and three $\ominus$ vertices. Their radial order and the way the internal edges connect
them come in three patterns, a \emph{chain} $\ominus_{t_1}\to\ominus_{h_1t_2}\to\ominus_{h_2}$, a \emph{join}
$\ominus_{t_1},\ominus_{t_2}\to\ominus_{h_1h_2}$ and a \emph{fork} $\ominus_{h_1}\leftarrow\ominus_{t_1t_2}\to\ominus_{h_2}$.
With one partition and merging of the positive legs, one tree of each pattern is drawn in Fig.~\ref{sm:fig:k4n8}.

\end{document}

%% file: figs_prl/inline_subset_defs.tex
\gdef\prlKphys{phys}\gdef\prlKzb{zb}\gdef\prlKpos{pos}\gdef\prlKoth{oth}\gdef\prlKdots{dots}%
\gdef\prlsblob#1#2{\vcenter{\hbox{\begin{tikzpicture}[x=0.34cm,y=0.4cm]
 \draw[black!35,line width=1.1pt] (0,0)--(5.4,0);
 \node[circle,draw=black!55,fill=black!10,inner sep=0pt,minimum size=3.6mm,font=\scriptsize] (V) at (2.7,2.2) {$V$};
 \foreach \x/\k/\l in {#1}{
  \ifx\k\prlKphys \draw[physl] (\x,0)--(V);\node[physdot] at (\x,0) {};\fi
  \ifx\k\prlKzb \draw[negl] (\x,0.06)--(V);\node[zbc] at (\x,0) {};\fi
  \ifx\k\prlKpos \draw[posl] (\x,0)--(V);\fi
  \ifx\k\prlKoth \draw[draw=black!30,thick] (\x,0)--(V);\fi
  \ifx\k\prlKdots \node[font=\footnotesize,text=black!85,inner sep=0pt] at ($(\x,0)!0.13!(V)$) {$\cdots$};\fi
  \node[font=\scriptsize,below,inner sep=1pt] at (\x,-0.04) {$\l$};}
 \node[font=\scriptsize,anchor=north,inner sep=0pt] at (2.7,-0.9) {#2};
\end{tikzpicture}}}}